\pdfoutput=1
\documentclass[a4paper,onecolumn,10pt,unpublished]{quantumarticle}
\pdfoutput=1
\usepackage[T1]{fontenc}
\usepackage[utf8]{inputenc}
\usepackage{amsmath,amssymb,amsthm,mathtools,bm}
\usepackage{graphicx,booktabs,microtype,enumitem}
\usepackage[numbers,sort&compress]{natbib}
\usepackage{tikz,pgfplots}
\usetikzlibrary{arrows.meta,positioning,calc}
\pgfplotsset{compat=1.18}
\usepackage{hyperref}
\setlist[enumerate]{leftmargin=*,itemsep=2pt,topsep=3pt}
\newtheorem{theorem}{Theorem}
\newtheorem{lemma}[theorem]{Lemma}
\newtheorem{proposition}[theorem]{Proposition}
\newtheorem{corollary}[theorem]{Corollary}
\theoremstyle{definition}

\newcommand{\R}{\mathbb R}
\newcommand{\N}{\mathbb N}
\newcommand{\K}{\mathcal K}
\newcommand{\Dhat}{\widehat\Delta_{\mathrm T}}
\newcommand{\rank}{\operatorname{rank}}
\newcommand{\Leb}{\operatorname{Leb}}
\newcommand{\dist}{\operatorname{dist}}
\newcommand{\supp}{\operatorname{supp}}
\newcommand{\TV}{\operatorname{TV}}
\newcommand{\Tr}{\operatorname{Tr}}

\newcommand{\St}{\mathsf S}
\newcommand{\Fl}{\mathsf F}
\newcommand{\Cloud}{\mathcal C}
\newcommand{\deff}{\delta_{\mathrm{eff}}}
\newcommand{\eps}{\varepsilon}
\newcommand{\ket}[1]{\lvert #1\rangle}
\newcommand{\bra}[1]{\langle #1\rvert}
\newcommand{\proj}[1]{\ket{#1}\!\bra{#1}}
\hypersetup{colorlinks=true,linkcolor=black,citecolor=black,urlcolor=black,
 pdftitle={Sharp rank costs of sharing entanglement catalysts},pdfauthor={}}

\title{Sharp rank costs of sharing entanglement catalysts}
\author{Junsoo KIM}
\affiliation{Department of Electrical and Computer Engineering, Seoul National University}
\author{Jungwoo Lee}
\affiliation{Department of Electrical and Computer Engineering, Seoul National University}
\date{October 30, 2026}
\begin{document}
\maketitle
\begin{abstract}
An entanglement catalyst may serve a single conversion or a whole workload of conversions, and sharing it can increase the Schmidt rank it needs exponentially. For fixed system dimension $d\ge4$ and spectral floor $\eta<1/d$, we prove that the worst-case common logarithmic rank for at most $M$ exact pure-state conversions with normalized trumping margin at least $\delta$ is
$\Theta_{d,\eta}(\min\{M\delta^{-1/2},\delta^{-1}\})$.
Separated requests add their individual costs up to a saturation scale $M\asymp\delta^{-1/2}$, beyond which a single class-wide catalyst is optimal in order. The lower bound follows from a localized curvature budget for the log-Laplace transform of the catalyst spectrum. The upper bounds come from explicit finite positive catalysts with rational witnesses. For calibrated spectral drift, a Cartesian product of $\ell_1$-balls has the same feasible catalysts as one explicit adverse pair. Finitely many prefix inequalities for that pair therefore certify feasibility for the continuum of nearby requests. We give an exact example whose optimal common rank is two. Unobserved mixed preparation noise is treated separately through an additive finite-reuse error bound.
\end{abstract}

\section{One resource, many conversions}
A bipartite pure state has a Schmidt representation
\[
  \ket{\psi_x}=\sum_{i=1}^d\sqrt{x_i}\ket{i}_A\ket{i}_B,
  \qquad x_i\ge0,\quad\sum_i x_i=1.
\]
It can be converted deterministically into a pure state with spectrum $y$ by local operations and classical communication (LOCC) if and only if $x\prec y$~\cite{Nielsen1999}, where $x\prec y$ means that every proper sum of the largest coordinates of $x$ is at most the corresponding sum for $y$. A pure catalyst with squared Schmidt spectrum $c$ enables the conversion whenever
\begin{equation}
  x\otimes c\prec y\otimes c,
  \label{eq:catalysis}
\end{equation}
and it is returned unchanged and uncorrelated with the system~\cite{JonathanPlenio1999}.

We ask how much larger a catalyst must be when the \emph{same spectrum} $c$ has to support many possible requests. The main theorem separates the cost of enabling one difficult conversion from the additional cost of sharing the catalyst across conversions. This additional cost saturates. Under calibrated drift, a single worst-case pair can represent many nearby requests.

We count repeated coordinates separately in the effective Schmidt rank $N=\#\{j:c_j>0\}$ and measure the cost by $\log N$ (natural logarithms). Supporting that rank locally requires $\lceil\log_2 N\rceil$ qubits, a quantity distinct from the entanglement entropy. The exact results use a common catalyst and allow the channel to depend on the request:
\[
  \exists c\quad\forall(x,y)\quad\exists\Lambda_{x,y}:
  \quad\Psi_x\otimes C\longmapsto\Phi_y\otimes C,
\]
The realized pure states, including their local bases, are calibrated well enough to choose the protocol. Section~\ref{sec:noise} treats unknown residual preparation errors in a separate model.

\paragraph{Contributions.}
All results concern exact deterministic LOCC conversions of calibrated pure states with a pure catalyst that is returned exactly, in fixed dimension $d\ge4$ and above a fixed spectral floor $\eta<1/d$, with the normalized trumping margin $\delta$ of Section~\ref{sec:sharing} taken sufficiently small.
\begin{enumerate}
\item \emph{Sharp workload law} (Theorem~\ref{thm:sharing}). The worst common log-rank of at most $M$ requests of margin $\delta$ is $\Theta_{d,\eta}(\min\{M\delta^{-1/2},\delta^{-1}\})$, with explicit finite rational catalysts attaining the upper bound and a pre-fixed family of pairs attaining the lower bound. In particular one request costs $\Theta(\delta^{-1/2})$ and the whole class costs $\Theta(\delta^{-1})$, so the cost of sharing saturates at $M\asymp\delta^{-1/2}$. The lower bound rests on a new localized curvature budget for the log-Laplace transform of a rank-$N$ spectrum.
\item \emph{Exact drift reduction} (Theorem~\ref{thm:cloud}). For calibrated drift within $\ell_1$-balls around a nominal source and target, the catalysts serving the whole Cartesian cloud are exactly those serving one adverse pair. Thus finitely many prefix inequalities decide feasibility and optimal rank for the continuum of requests. We give an exact rational example whose optimal common rank is two, and a margin budget under which the cloud keeps the single-pair order $\delta^{-1/2}$.
\item \emph{Noise} (Proposition~\ref{prop:noise}). Unobserved mixed preparation noise and implementation error accumulate additively over $T$ uses of the same ideal catalyst, with no extra rank. We also rule out exact return under a depolarizing component and prove a rank-independent error floor.
\end{enumerate}

\paragraph{Reading guide.}
Section~\ref{sec:sharing} states the sharing law and explains its mechanism. Section~\ref{sec:drift} gives a finite feasibility test for calibrated drift, and Section~\ref{sec:noise} bounds the error over repeated uses. Section~\ref{sec:scope} discusses refinements and the limits of these results. Appendix~\ref{app:setup} gives the precise statements, and Appendices~\ref{app:prelim}--\ref{app:noise} contain the proofs.

\section{The sharp cost of sharing}\label{sec:sharing}
\subsection{The normalized margin}
Fix the dimension $d$ and a coordinate floor $\eta>0$. Write
\[
  \Delta_d^\eta=\{p\in\R^d:p_i\ge\eta,\ \sum_i p_i=1\},
  \quad P_p(r)=\sum_i p_i^r,
\]
and set $L_p(r)=\log P_p(r)$ and $H(p)=-\sum_i p_i\log p_i$. The normalized entropic gap of a pair $(x,y)$ at order $r$ is
\begin{equation}
  \Gamma_r(x,y)=
  \begin{cases}
    [L_y(r)-L_x(r)]/(-r),&r<0,\\
    \frac1d\sum_i\log(x_i/y_i),&r=0,\\
    [L_x(r)-L_y(r)]/[r(1-r)],&0<r<1,\\
    H(x)-H(y),&r=1,\\
    [L_y(r)-L_x(r)]/(r-1),&r>1,
  \end{cases}
  \label{eq:gamma}
\end{equation}
with endpoint values $\Gamma_{+\infty}=\log(y_{\max}/x_{\max})$ and $\Gamma_{-\infty}=\log(x_{\min}/y_{\min})$. The margin and the class of pairs we study are
\begin{equation}
  \begin{aligned}
    \Dhat(x,y)&=\min_{r\in\R\cup\{-\infty,+\infty\}}\Gamma_r(x,y),\\
    \K_{d,\eta,\delta}&=\{(x,y)\in\Delta_d^\eta\times\Delta_d^\eta:
    \Dhat(x,y)\ge\delta\}.
  \end{aligned}
  \label{eq:class}
\end{equation}
The divisions in Eq.~\eqref{eq:gamma} remove the zeros forced at orders zero and one by normalization. A positive margin is equivalent to the strict trumping inequalities at all finite orders~\cite{Turgut2007,Klimesh2007} together with strict separation of both extreme coordinates, so it is slightly stronger than catalytic convertibility. Smaller $\delta$ admits pairs closer to this boundary. The margin measures how hard a conversion is; it is neither a conversion error nor a permitted change of the catalyst.

\subsection{The workload law}
For a nonempty request set $\mathcal A$, let $N(\mathcal A)$ be the minimum effective rank of a finite positive catalyst that serves every member of $\mathcal A$, or $\infty$ if there is none, and write $N(x,y)$ for a single pair. For finite workloads define
\[
  \begin{gathered}
    U_M=\sup_{\substack{F\subseteq\K_{d,\eta,\delta}\\1\le|F|\le M}}N(F),\\
    I=U_1,\qquad U=N(\K_{d,\eta,\delta}),
  \end{gathered}
\]
with the convention that an empty class has cost one.

\begin{theorem}[Sharp workload cost]\label{thm:sharing}
Fix $d\ge4$ and $0<\eta<1/d$. Uniformly over all integers $M\ge1$ and all sufficiently small $\delta>0$,
\begin{equation}
  \boxed{\log U_M=\Theta_{d,\eta}\!\left(
  \min\{M\delta^{-1/2},\delta^{-1}\}\right).}
  \label{eq:main}
\end{equation}
In particular,
\begin{equation}
  \log I=\Theta_{d,\eta}(\delta^{-1/2}),
  \qquad\log U=\Theta_{d,\eta}(\delta^{-1}).
  \label{eq:endpoints}
\end{equation}
The upper bounds are attained by finite positive rational catalysts, also for real input spectra. The lower bound is a worst-workload statement: some workloads of size $M$ attain its order, but not every workload does.
\end{theorem}

\begin{figure}[t]
\centering
\begin{tikzpicture}
\begin{loglogaxis}[
 width=14.5cm,height=5.2cm,
 xmin=0.01,xmax=100,ymin=0.008,ymax=2.2,
 xlabel={$m=M\sqrt\delta$},ylabel={scaling function $f(m)$},
 xtick={0.01,0.1,1,10,100},
 xticklabels={$10^{-2}$,$10^{-1}$,$1$,$10$,$10^2$},
 ytick={0.01,0.1,1},yticklabels={$10^{-2}$,$10^{-1}$,$1$},
 axis lines=left,tick align=outside,
 tick label style={font=\fontsize{8}{10}\selectfont},label style={font=\fontsize{9}{11}\selectfont},
 clip=false,minor tick num=0]
\addplot[black,very thick] coordinates {(0.01,0.01) (1,1) (100,1)};
\addplot[black,densely dashed,thin] coordinates {(1,0.008) (1,1)};
\node[font=\fontsize{8}{10}\selectfont,anchor=west] at (axis cs:0.016,0.55) {additive cost};
\node[font=\fontsize{8}{10}\selectfont,anchor=south] at (axis cs:15,1.08) {saturation};
\node[font=\fontsize{8}{10}\selectfont,anchor=north west,fill=white,inner sep=1pt] at (axis cs:1.4,0.20) {$f(m)=\min\{m,1\}$};
\end{loglogaxis}
\end{tikzpicture}
\caption{\textbf{The saturation scale of sharing.} The curve plots $f(m)=\min\{m,1\}$ with $m=M\sqrt\delta$. Theorem~\ref{thm:sharing} gives $\delta\log U_M=\Theta_{d,\eta}(f(m))$. The plot shows only the asymptotic order and contains no optimal-rank data. The theorem determines neither the prefactor nor the exact crossover at finite margin.}
\label{fig:sharing}
\end{figure}
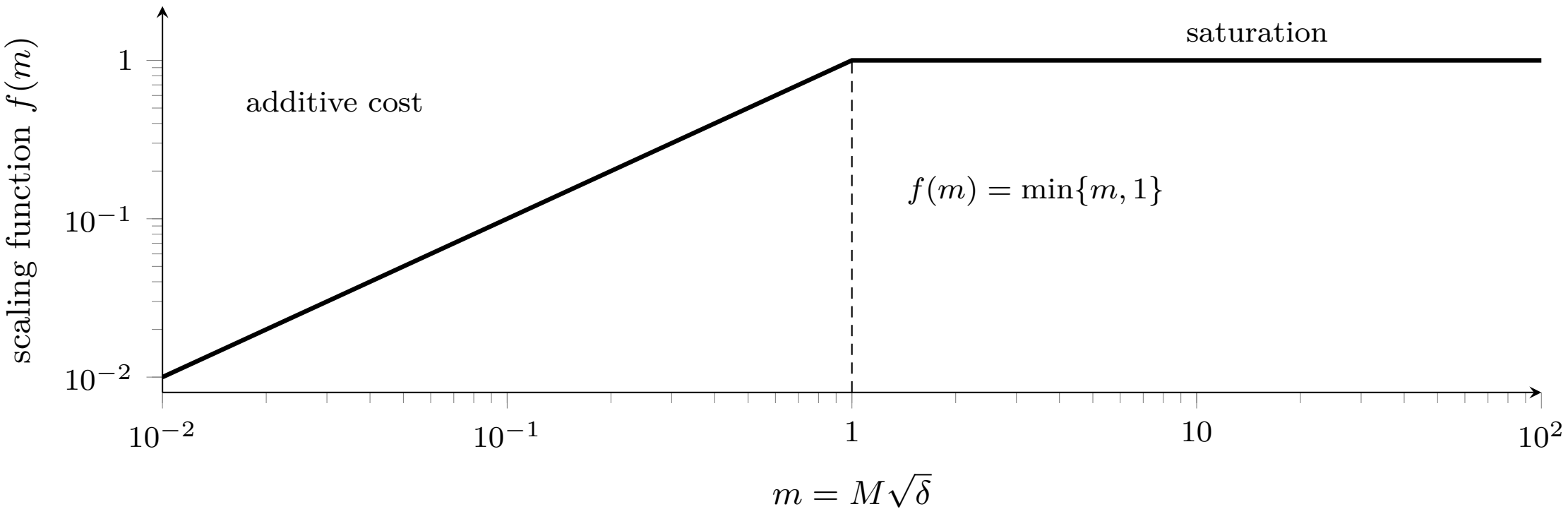

Figure~\ref{fig:sharing} shows the crossover. Below $M\asymp\delta^{-1/2}$, each separated difficult request adds to the required logarithmic rank. Above that scale, one full-class catalyst gives the upper bound of the stated order. Repeating an easy pair does not increase its rank requirement. In dimensions two and three, the two endpoint inequalities already imply ordinary majorization, so every nonempty class has cost one. This explains the restriction $d\ge4$.

\subsection{Where the exponents come from}
The upper bound takes the smaller of two bounds. Tensoring $M$ individual catalysts adds their logarithmic ranks and gives $O(M/\sqrt\delta)$. A construction that depends only on the class parameters serves the whole class and gives $O(1/\delta)$.

For the lower bound, introduce the upper hinge $H_p(t)=\sum_i(p_i-t)_+$ and its signed logarithmic form
\[
  \phi(v)=e^{-v}[H_y(e^v)-H_x(e^v)].
\]
Majorization is equivalent to nonnegativity of this hinge difference, and its bilateral Laplace transform is
\begin{equation}
  F(s)=\int\phi(v)e^{sv}\,dv
  =\frac{P_y(s)-P_x(s)}{s(s-1)},
  \label{eq:hinge}
\end{equation}
with removable values at zero and one. Tensoring the pair with $c$ multiplies this transform by $P_c(s)$~\cite{Pereira2013}.

A catalyst that works makes the product hinge nonnegative, so the log-Laplace transform of the product is convex, and hence
\begin{equation}
  (\log P_c)''(s)\ge-(\log F)''(s).
  \label{eq:curvature}
\end{equation}
On the other hand, a rank-$N$ spectrum has only $O(\log N)$ of weighted integrated curvature on a fixed positive-order interval (Appendix~\ref{app:lower}). Near a lifted quadratic contact, $F(s)$ has the local shape $a\delta+b(s-\alpha)^2$ with $a,b>0$, so just beside the contact $\log F$ has negative curvature of order $\delta^{-1}$ over a window of width $\sqrt\delta$. One request therefore forces
\[
  \log N\gtrsim
  \underbrace{\delta^{-1}}_{\text{curvature height}}
  \underbrace{\sqrt\delta}_{\text{window width}}
  =\delta^{-1/2}.
\]
Moving the contact produces disjoint windows whose costs add, but only $O(\delta^{-1/2})$ of them fit in a fixed interval. Both regimes of Eq.~\eqref{eq:main} follow (Appendix~\ref{app:lower}).

The main analytic construction gives the matching individual upper bound. It uses a weighted budget on the complex roots of $F$, residual smoothing, and positive sine kernels to produce a continuous multiplier, then discretizes it with positive integer counts. The rank depends on both the support of the profile and the counts (Appendix~\ref{app:individual}). The common upper bound instead uses a single class-dependent envelope (Appendices~\ref{app:prelim} and \ref{app:common}). With $b=1+\lceil\log_2(1/\eta)\rceil$ and $\Delta=\min\{\delta,1\}$, this construction gives $\log N=O(b^3/\Delta)$. Its grouped rational compiler runs in time polynomial in $d$, the parameter bit length, and $\Delta^{-1}$. The individual construction establishes existence and a rank bound without an efficient pair-dependent compiler.

\section{A drift cloud reduces to one pair}\label{sec:drift}
The source and target spectra may drift from their nominal values. For decreasingly ordered probability vectors define
\[
  \begin{aligned}
    B_r(p)&=\{\widehat p\in\Delta_d^\downarrow:\|\widehat p-p\|_1\le r\},\\
    \Cloud&=B_{r_x}(x)\times B_{r_y}(y).
  \end{aligned}
\]
The radii are $\ell_1$ distances between \emph{squared} Schmidt coefficients, not trace distances between states, and each realization in the cloud is still a calibrated pure-state request.

Let $\mathsf S_r(p)$ and $\mathsf F_r(p)$ be the steepest and the flattest spectra in the ball. By the extremal-majorization result of Ref.~\cite{Horodecki2018},
\[
  \mathsf F_r(p)\prec\widehat p\prec\mathsf S_r(p)
  \quad\text{for every }\widehat p\in B_r(p),
\]
and both extrema belong to the ball: steepening moves mass from the smallest coordinates to the largest, and flattening clips the large coordinates and fills the small ones. The adverse source and target are
\[
  x^+=\mathsf S_{r_x}(x),\qquad y^-=\mathsf F_{r_y}(y).
\]
These spectra are used to test feasibility without physically mixing or averaging states.

\begin{theorem}[Exact cloud reduction]\label{thm:cloud}
A finite positive catalyst works for every pair in the Cartesian cloud $\Cloud$ if and only if it works for $(x^+,y^-)$. Consequently,
\begin{equation}
  \boxed{N(\Cloud)=N(x^+,y^-).}
  \label{eq:cloud}
\end{equation}
For a union of $m$ clouds, the feasible catalysts are exactly those serving the $m$ corresponding adverse pairs.
\end{theorem}
\begin{proof}
Tensor stability of majorization and transitivity give
\[
  \widehat x\otimes c\prec x^+\otimes c
  \prec y^-\otimes c\prec\widehat y\otimes c
\]
for every pair in the cloud. The converse holds because the adverse pair itself belongs to the cloud, and applying the equivalence to each cloud proves the union statement.
\end{proof}

\begin{figure}[t]
\centering
\begin{tikzpicture}[x=1cm,y=1cm,>=Stealth,
 every node/.style={font=\fontsize{9}{11}\selectfont},
 spectrum/.style={draw,rounded corners=1pt,minimum width=3.40cm,minimum height=0.82cm,align=center,inner sep=4pt}]
\node[spectrum] (sx) at (2.0,2.45) {$\widehat x\in B_{r_x}(x)$\\\fontsize{8}{10}\selectfont realized source};
\node[spectrum] (sy) at (12.5,2.45) {$\widehat y\in B_{r_y}(y)$\\\fontsize{8}{10}\selectfont realized target};
\node[spectrum] (ax) at (2.0,0.65) {$x^+=\mathsf S_{r_x}(x)$\\\fontsize{8}{10}\selectfont more concentrated};
\node[spectrum] (ay) at (12.5,0.65) {$y^-=\mathsf F_{r_y}(y)$\\\fontsize{8}{10}\selectfont flatter};
\draw[->] (sx.south) -- node[right,font=\fontsize{8}{10}\selectfont] {$\widehat x\prec x^+$} (ax.north);
\draw[->] (ay.north) -- node[right,font=\fontsize{8}{10}\selectfont] {$y^-\prec\widehat y$} (sy.south);
\draw[->,thick] (ax.east) -- node[above,font=\fontsize{8}{10}\selectfont] {certify with $c$} (ay.west);
\draw[->,densely dashed] (sx.east) -- node[above,font=\fontsize{8}{10}\selectfont] {same catalyst $c$} (sy.west);
\node[font=\fontsize{8}{10}\selectfont,align=center] at (7.25,-0.15) {one adverse pair $\Longleftrightarrow$ the entire Cartesian cloud};
\end{tikzpicture}
\caption{\textbf{One certificate for an infinite cloud.} It suffices to test catalytic feasibility for the lower arrow. The vertical majorization relations then give feasibility for every request in the upper row. The test is also necessary because the lower-row pair is an admissible request. All requests use the same catalyst, while the LOCC protocol may depend on the realized pair.}
\label{fig:cloud}
\end{figure}
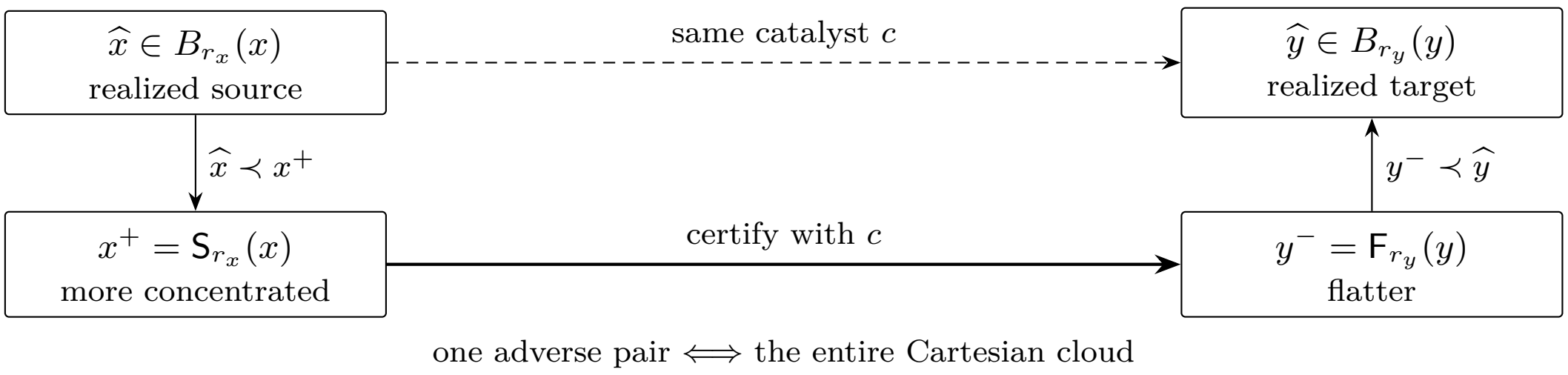

The reduction in Figure~\ref{fig:cloud} needs no finite net, although the adverse pair may be harder than the nominal pair. For a correlated subset of the Cartesian cloud, the test remains sufficient but need not be necessary because the simultaneous adverse pair may lie outside the subset.

\subsection{A margin budget for calibrated drift}
Suppose the nominal pair lies in $\K_{d,\eta,\delta}$ and $0\le r_x,r_y\le\eta$. Every coordinate in the cloud is then at least $\eta/2$, and the uniform Lipschitz continuity of the normalized margin (Appendix~\ref{app:prelim}) gives the sufficient bound
\begin{equation}
  \begin{aligned}
    \Lambda_\eta&=\frac{4(1+\log(2/\eta))}{\eta},\\
    \deff&=\delta-\Lambda_\eta(r_x+r_y).
  \end{aligned}
  \label{eq:effective}
\end{equation}
If $\deff>0$, the individual upper bound applied to the adverse pair yields
\begin{equation}
  \log N(\Cloud)\le C_{d,\eta}\deff^{-1/2}
  \label{eq:driftbound}
\end{equation}
for sufficiently small nominal margin. The cloud therefore retains the single-pair order as long as the drift consumes only a fixed fraction of the margin. The condition is only sufficient, so $\deff\le0$ does not prove infeasibility.

For $M$ operating points, replace $r_x+r_y$ in Eq.~\eqref{eq:effective} by the largest radius sum. The same argument gives
\begin{equation}
  \log N\!\left(\bigcup_{i=1}^M\Cloud_i\right)
  \le C_{d,\eta}\min\{M\deff^{-1/2},\deff^{-1}\},
  \label{eq:driftwork}
\end{equation}
where $M$ counts nominal points rather than drift realizations. Appendix~\ref{app:drift} gives the matching worst-center lower bound when the drift consumes at most half of the nominal margin.

\subsection{An exact finite-rank example}
For a given catalyst define the minimum proper-prefix slack
\[
  \begin{gathered}
    s_c(x,y)=\min_{1\le k<dN}[T_k(y\otimes c)-T_k(x\otimes c)],\\
    T_k(p)=\sum_{i=1}^kp_i^\downarrow.
  \end{gathered}
\]
The adverse pair attains the worst slack over the cloud,
\begin{equation}
  \inf_{\Cloud}s_c=s_c(x^+,y^-).
  \label{eq:slack}
\end{equation}
A simpler sufficient test is $r_x+r_y\le2s_c(x,y)$, because the slack can decrease by at most $(r_x+r_y)/2$ (Appendix~\ref{app:drift}). Neither test depends on the asymptotic constructions.

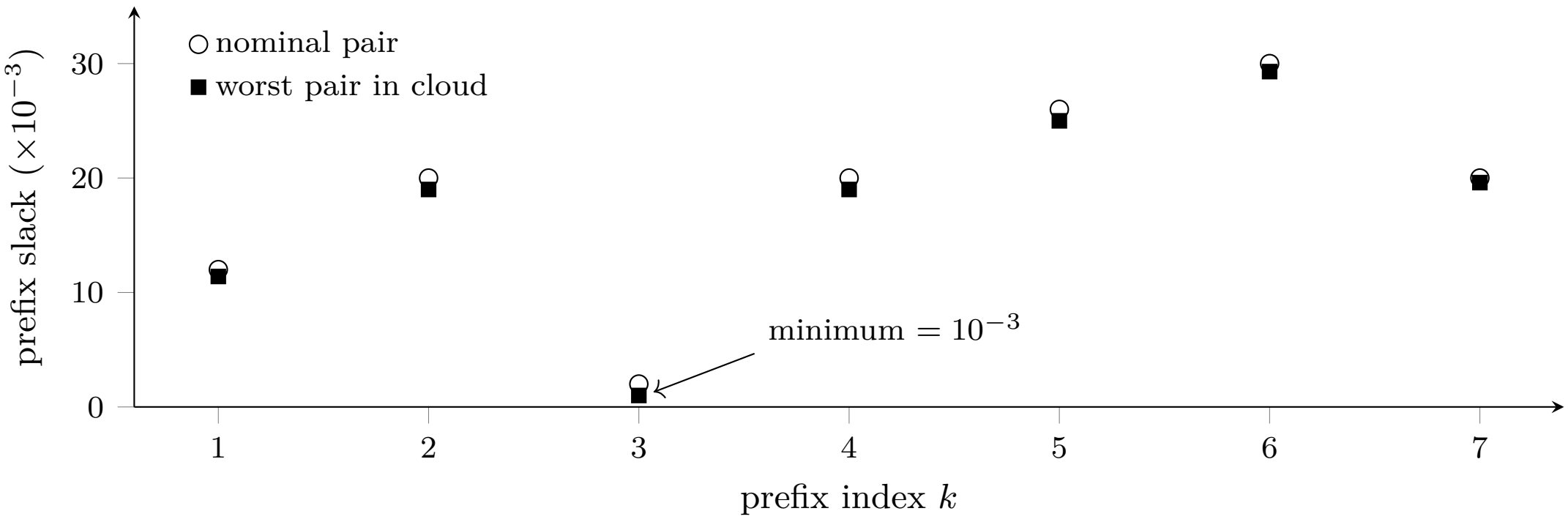
\begin{figure}[t]
\centering
\begin{tikzpicture}
\begin{axis}[
 width=14.5cm,height=5.2cm,
 xmin=0.6,xmax=7.4,ymin=0,ymax=35,
 xlabel={prefix index $k$},ylabel={prefix slack $(\times10^{-3})$},
 xtick={1,2,3,4,5,6,7},ytick={0,10,20,30},
 axis lines=left,tick align=outside,
 tick label style={font=\fontsize{8}{10}\selectfont},label style={font=\fontsize{9}{11}\selectfont},
 legend style={font=\fontsize{8}{10}\selectfont,draw=none,at={(0.03,0.98)},anchor=north west,cells={anchor=west}},
 clip=false]
\addplot[black,only marks,mark=o,mark size=2.3pt] table[x=k,y=nominal,col sep=space]{figures/data/certificate.dat};
\addlegendentry{nominal pair}
\addplot[black,only marks,mark=square*,mark size=1.8pt] table[x=k,y=adverse,col sep=space]{figures/data/certificate.dat};
\addlegendentry{worst pair in cloud}
\node[font=\fontsize{8}{10}\selectfont,anchor=west,align=left] (note) at (axis cs:3.55,7) {minimum $=10^{-3}$};
\draw[->,thin] (note.south west) -- (axis cs:3.07,1.3);
\end{axis}
\end{tikzpicture}
\caption{\textbf{Seven inequalities certify a continuum.} The plot shows exact prefix gaps for the nominal and adverse pairs, both with $c=(0.6,0.4)$. Every gap is positive, and the smallest adverse gap is $1/1000$ at $k=3$. Each proper prefix has a marker. The supplied rational-arithmetic verifier reproduces the plotted values.}
\label{fig:certificate}
\end{figure}

Consider
\[
  \begin{aligned}
    x&=(0.51,0.24,0.13,0.12),\\
    y&=(0.53,0.21,0.19,0.07),\qquad c=(0.6,0.4).
  \end{aligned}
\]
For $r_x=r_y=10^{-3}$ the adverse pair is
\[
  \begin{aligned}
    x^+&=(0.5105,0.24,0.13,0.1195),\\
    y^-&=(0.5295,0.21,0.19,0.0705).
  \end{aligned}
\]
All seven product-prefix gaps are positive, with exact minimum $10^{-3}$ (Fig.~\ref{fig:certificate}). The nominal pair violates ordinary majorization at its second prefix, $0.75>0.74$, which rules out rank one. Hence the \emph{optimal common rank of the entire cloud is exactly two}. The certificate uses exact rational arithmetic on the adverse pair rather than sampling the cloud.

\section{Noise gives a finite-reuse guarantee}\label{sec:noise}
Here the mixed preparation noise is unobserved, unlike the realized spectra in the calibrated drift model. Write $\Psi_t$, $\Phi_t$, and $C$ for the ideal pure input, target, and catalyst density operators. The calibrated ideal channels satisfy
\[
  \Lambda_t(\Psi_t\otimes C)=\Phi_t\otimes C.
\]
Let $D(\rho,\sigma)=\tfrac12\|\rho-\sigma\|_1$ be the trace distance. Assume an initial catalyst error $D(\widetilde C_0,C)\le\zeta_0$; at use $t$ a fresh input satisfies $D(\rho_t,\Psi_t)\le\eps_t$, and the implemented CPTP channel satisfies
\[
  \tfrac12\|\widetilde\Lambda_t-\Lambda_t\|_\diamond\le\nu_t.
\]
The diamond norm controls the channel error even on inputs correlated with a reference. Fresh inputs are assumed independent of the earlier outputs and of the catalyst. The bound does not cover unmodeled device memory.

\begin{proposition}[Joint finite-reuse bound]\label{prop:noise}
For any predetermined sequence of $T$ calibrated requests using the same ideal catalyst, the retained outputs and the final catalyst satisfy
\begin{equation}
  \boxed{D\!\left(\Omega^{(T)},\bigotimes_{t=1}^T\Phi_t\otimes C\right)
  \le\zeta_0+\sum_{t=1}^T(\eps_t+\nu_t).}
  \label{eq:reuse}
\end{equation}
\end{proposition}
\begin{proof}
Let $e_{t-1}$ be the joint error after the preceding use. Appending the fresh independent input adds at most $\eps_t$; applying the ideal channel does not increase the trace distance; replacing it by the implemented channel adds at most $\nu_t$, also when the earlier outputs act as a reference. Hence $e_t\le e_{t-1}+\eps_t+\nu_t$ with $e_0\le\zeta_0$.
\end{proof}

The bound allows the actual catalyst to become correlated with earlier outputs. For requests as in Eq.~\eqref{eq:driftwork}, the ideal rank bound needs no additional factor depending on $T$.

Arbitrary contamination $\rho_t=(1-\eps_t)\Psi_t+\eps_t\tau_t$ satisfies the input assumption without any knowledge of $\tau_t$. For uniform per-use bounds, a total error budget $\beta$ is guaranteed by
\[
  \zeta_0+T(\eps+\nu)\le\beta.
\]
This worst-case bound gives neither a measured catalyst lifetime nor a fault-tolerance threshold. The parameter $\nu$ measures error over the entire protocol rather than at one gate, and it may grow with the complexity of the implementation. The exact-rank lower bounds do not transfer automatically to an approximate-return optimization problem.

\paragraph{Why exact return cannot be promised under arbitrary noise.}
Any nonzero depolarizing component rules out a deterministic exact entangled pure output together with exact return of a finite pure catalyst. If the convex mixture were mapped to a pure product output, every product-basis component of the depolarizing branch would have to produce the same output. That would raise the Schmidt rank from $N$ to $r_yN>N$, which LOCC cannot do. The full proof and a rank-independent contamination error floor are in Appendix~\ref{app:noise}. The result does not exclude mixed-to-mixed catalysis~\cite{Eisert2000}.

An accessible classical preparation flag identifies which branch protocol to use. A catalyst common to the branches therefore implements the flagged mixtures \emph{exactly}, for every mixture distribution (Appendix~\ref{app:noise}). An unobserved ensemble decomposition provides no such flag. Table~\ref{tab:scope} summarizes the three models.

\par\medskip\noindent
\begin{minipage}{\linewidth}\captionsetup{hypcap=false}
\captionof{table}{\textbf{Three uncertainty models and their guarantees.} The exact claims share a catalyst, not an uncalibrated channel.}
\label{tab:scope}
\centering\small
\begin{tabular}{@{}p{0.43\columnwidth}p{0.51\columnwidth}@{}}
\toprule
Allowed variation & Return guarantee\\
\midrule
Calibrated pure-state drift & Exact output and product return; adverse-pair certificate.\\[4pt]
Hidden mixed noise; imperfect implementation & Approximate \emph{joint} return; additive reuse error.\\[4pt]
Accessible classical flags & Exact flagged conversion and product return.\\
\bottomrule
\end{tabular}
\end{minipage}\par\medskip

\section{Further structure and limits}\label{sec:scope}
\paragraph{Which requests are costly to share?}
For the fixed-target family constructed in Appendix~\ref{app:lower}, what matters is the set of positions each quadratic contact can occupy. Two nonempty compact workloads with the same projection onto each contact coordinate have common log-ranks of the same order at the same margin scale, even if the contacts move together in one workload and independently in the other. Appendix~\ref{app:setup} states the projection law and its consequences for selecting a catalyst from a menu; Appendix~\ref{app:selection} gives the proofs. The menu bounds match within this family; only the lower bound extends to the full class.

\paragraph{Boundary refinement.}
When a drift cloud reaches its boundary through a transverse quadratic contact, with all other gaps and all coordinates positive, its common log-rank diverges as $\Theta((\rho_*-\rho)^{-1/2})$ (Appendix~\ref{app:drift}). Degenerate, endpoint-limited and multi-contact boundary paths are not classified.

\paragraph{Relation to prior work.}
Bandyopadhyay and Roychowdhury considered a common catalyst for two requests~\cite{Bandyopadhyay2002}. The tensor stability of majorization~\cite{DaftuarKlimesh2001} permits aggregation of individual catalysts; Datta et al.\ use such aggregation with exact marginal return and approximate joint output~\cite{Datta2024}. The pairwise characterization and transform methods~\cite{Turgut2007,Klimesh2007,Pereira2013} are related to earlier work on nonnegative convolutions~\cite{Diamond1978}. Elkouss et al.\ give finite sufficient conditions for the existence of a catalyst~\cite{Elkouss2026}. Here we bound the rank needed for one request and for a shared workload, counting repeated coordinates in both cases.

Earlier bounds constrain the Schmidt rank of a catalyst for a single pure-state pair~\cite{Sanders2009,Grabowecky2019}. The entropy--varentropy bound of Boes et al.\ concerns catalyst dimension under unital operations that permit correlations~\cite{Boes2022}. For catalyst selection, the exponents have counterparts in high-rate quantization~\cite{Koch2018,Gyorgy2000}; the bound on the set of requests served by one catalyst is the additional input here. The drift extrema are due to Ref.~\cite{Horodecki2018}. Channel contractivity and the telescoping reuse argument are standard. Exact return on a neighborhood by one fixed channel is a stronger requirement than pair-adaptive calibration~\cite{Son2026}. The noisy guarantee permits nonzero joint error and does not establish exact return under the stronger requirement.

\paragraph{Scope and outlook.}
The sharp asymptotics fix $d$ and $\eta$ and take $\delta$ sufficiently small. Optimal constants, practical state preparation, efficient synthesis of individual catalysts, and the optimal rank--error trade-off under approximate return remain open. For a workload, design the catalyst for the requests it must support, use the adverse pair to certify each calibrated drift cloud, and account separately for unobserved errors over reuse. The rank-two example shows this certificate at finite size without any of the asymptotic constructions.

\paragraph{Proofs and data.}
Appendix~\ref{app:setup} restates every result above in the form in which it is proved and points to its proof. The individual and effective-margin upper bounds depend on the construction of Appendix~\ref{app:individual}; the exact cloud equivalence and the finite-prefix certificate do not. Exact figure values and a runnable rational-arithmetic certificate are supplied with the source. The scaling plot is schematic, and the certificate plot is an exact calculation.

\bibliographystyle{quantum}
\bibliography{references}
\appendix
\section{Notation and precise statements}\label{app:setup}
The appendices use the notation of Section~\ref{sec:sharing}: $\Delta_d^\eta$, the power sums $P_r(u)=P_u(r)=\sum_iu_i^r$, $L_u=\log P_u$, the normalized branch gap $\Gamma_r$ of Eq.~\eqref{eq:gamma} with endpoint values $\Gamma_{\pm\infty}$, the compactified margin $\Dhat$ and the class $\K_{d,\eta,\delta}$ of Eq.~\eqref{eq:class}. In addition, $\Delta_d=\{u\in\R_{\ge0}^d:\sum_iu_i=1\}$, $u^\downarrow$ is the nonincreasing rearrangement, $T_k(u)=\sum_{i\le k}u_i^\downarrow$, and $a\prec b$ for equal-mass vectors means $T_k(a)\le T_k(b)$ for all proper $k$. A finite catalyst is $c\in\Delta_N$ with $x\otimes c\prec y\otimes c$; we then write $x\prec_{\mathrm T}y$. The minimum proper-prefix slack $s_c(x,y)$ is defined in Section~\ref{sec:drift}; $c$ catalyzes $(x,y)$ iff $s_c(x,y)\ge0$, strictly iff $s_c(x,y)>0$. We also write $\K(d,\eta,\delta)=\K_{d,\eta,\delta}$ and $\overline\R=\R\cup\{\pm\infty\}$ with the two-point compactification. The results of the main text are restated here in the form in which they are proved: Theorem~\ref{thm:sharing} is Theorem~\ref{thm:workload}, Theorem~\ref{thm:cloud} is Theorem~\ref{thm:cloudreduction}, and Proposition~\ref{prop:noise} is Corollary~\ref{cor:reuse}.

\subsection{The margin and the class}
\begin{proposition}[Margin characterization]\label{prop:margin}
Let $x,y\in\Delta_d$ be positive and not permutations of one another. Then $\Dhat(x,y)>0$ if and only if
\begin{equation}
  x\prec_{\mathrm T}y,\qquad x_{\max}<y_{\max},\qquad x_{\min}>y_{\min}.
  \label{eq:strictend}
\end{equation}
Moreover, $\Gamma_r$ is jointly continuous in $(x,y,r)$ on every $\Delta_d^\eta\times\Delta_d^\eta\times\overline\R$.
\end{proposition}
\begin{proof}
For positive nonpermutation vectors, the Klimesh--Turgut theorem~\cite{Turgut2007,Klimesh2007} states that $x\prec_{\mathrm T}y$ exactly when every finite branch in Eq.~\eqref{eq:gamma} is strictly positive. The endpoint values are positive exactly when the two coordinate inequalities in Eq.~\eqref{eq:strictend} hold. Taylor expansion removes the singularities at $r=0,1$, and factoring out the extreme coordinates gives the limits at $\pm\infty$. The uniform estimates of Appendix~\ref{app:prelim} give joint continuity on the compact product. The minimum is therefore attained, and positivity of all branches is equivalent to positivity of the minimum.
\end{proof}
The class $\K_{d,\eta,\delta}$ is therefore compact, and its endpoint components give
\begin{equation}
  x_{\max}/y_{\max}\le e^{-\delta},\qquad y_{\min}/x_{\min}\le e^{-\delta}.
  \label{eq:ratios}
\end{equation}
The class may be empty; universal statements are then vacuous.

\subsection{Sharp workload and full-class rank laws}
Let $N(F)$ be the minimum effective rank of a finite positive catalyst common to a nonempty finite set $F$ of pairs, and write $N(x,y)$ for the corresponding minimum for one pair. Define
\begin{align}
  U_M(d,\eta,\delta)&=\sup_{\substack{F\subseteq\K_{d,\eta,\delta}\\1\le|F|\le M}}N(F),\qquad I=U_1,
  \label{eq:UM}
  \\
  U(d,\eta,\delta)&=\min\{\rank(c):c\text{ catalyzes all of }\K_{d,\eta,\delta}\}.
  \label{eq:U}
\end{align}
We delete zero catalyst coordinates and count the remaining positive coordinates with multiplicity to obtain the effective rank. On an empty class all costs are one. Tensoring finitely many individual catalysts gives a finite common catalyst, so the finite-workload integer minima exist. The uniform upper bounds below also give a full-class catalyst and make the supremum a maximum.

\begin{theorem}[Sharp finite-workload rank law]\label{thm:workload}
Fix $d\ge4$ and $0<\eta<1/d$. There are positive constants depending only on $d,\eta$, and $\delta_0\in(0,1]$, such that jointly for every integer $M\ge1$ and $0<\delta\le\delta_0$,
\begin{equation}
  \log U_M(d,\eta,\delta)
  =\Theta_{d,\eta}\!\left(\min\{M\delta^{-1/2},\delta^{-1}\}\right).
  \label{eq:workload}
\end{equation}
The upper bound is attained by finite positive rational common catalysts, for arbitrary real input spectra. For the lower bound a family of at most $M$ pairs can be fixed in advance, independently of the tested catalyst. The same law holds for lists of exactly $M$ pairs with repetition, or sets of exactly $M$ distinct pairs.
\end{theorem}
To attain the upper bound, we tensor individual catalysts or use the full-class common catalyst, choosing whichever has smaller rank. The lower bound uses $\min\{M,O(\delta^{-1/2})\}$ separated contact windows. The localized curvature budget gives an additive logarithmic-rank cost for each window. The proof is in Appendix~\ref{app:lower}. The theorem concerns the worst workload, so repeated copies of an easy pair need not incur the lower bound.

\begin{corollary}[Sharp individual and full-class endpoints]\label{cor:endpoints}
In the same regime,
\begin{equation}
  \begin{gathered}
    \log I(d,\eta,\delta)=\Theta_{d,\eta}(\delta^{-1/2}),\\
    \log U(d,\eta,\delta)=\Theta_{d,\eta}(\delta^{-1}).
  \end{gathered}
  \label{eq:individual}
\end{equation}
Both upper bounds have finite positive rational witnesses; the individual upper bound is uniform over the full real class, including vanishing endpoint gaps and permutation limits.
\end{corollary}
\begin{proof}
Taking $M=1$ gives the bounds for $I$. Since $U\ge U_M$, choosing $M=\lceil\delta^{-1/2}\rceil$ gives the lower bound on $U$. The common upper bound follows from Theorem~\ref{thm:14}, and the individual upper bound follows from Theorem~\ref{thm:16}. The all-floor contact witnesses of Appendix~\ref{app:lower} show that the classes are nonempty for all sufficiently small margins.
\end{proof}
In dimensions two and three the endpoint inequalities already imply ordinary majorization, so all costs are one on nonempty classes; at $\eta=1/d$ positive-margin classes are empty.

\begin{corollary}[Quantitative sharing overhead]\label{cor:overhead}
In the regime of Corollary~\ref{cor:endpoints},
\begin{equation}
  \frac{\log I}{\log U}=\Theta_{d,\eta}(\sqrt\delta),\qquad
  \log(U/I)=\Theta_{d,\eta}(\delta^{-1}).
  \label{eq:overhead}
\end{equation}
\end{corollary}
For general class parameters, put $b=1+\lceil\log_2(1/\eta)\rceil$ and $\Delta=\min\{\delta,1\}$. The common construction gives the absolute bound $\log U=O(b^3/\Delta)$, a uniform rational proper-prefix reserve, and a parameter-only compiler. With rational input length $B$, the compiler returns $O(db^{10}\Delta^{-6})$ groups, multiplicities of $O(b^3\Delta^{-1})$ bits, and coordinates and a reserve of
$O(db^7\Delta^{-4}[1+\log(db/\Delta)]+b^3\Delta^{-2}B)$ bits, in time polynomial in $d,B,\Delta^{-1}$. For fixed margin and polynomial inverse floor, the rank bound requires $O(\log^3d)$ support qubits. The individual existence proof provides no efficient pair-dependent compiler.

\subsection{Independent contacts and catalyst selection}
Fix an integer $k\ge1$, $d\ge2k+2$ and $0<\eta<1/d$. Theorem~\ref{thm:25} constructs one fixed target $y$ and an analytic, injective source family $x_\theta$ of derivative rank $k$, indexed by a box $\Theta=\prod_{j=1}^k I_j$ of pairwise disjoint closed intervals $I_j\Subset(1,\infty)$. Every member has exactly the $k$ independently movable quadratic contacts $\theta=(\alpha_1,\ldots,\alpha_k)$ and otherwise strict normalized gaps, including the endpoints, with all coordinates strictly above the floor. One fixed lift and calibration,
\[
  p_\theta=(x_{\theta,\eps},y),\qquad
  x_{\theta,\eps}=(1-\eps)x_\theta+\eps u_d,\qquad \eps=\delta/\mu,
\]
put the whole family in $\K_{d,\eta,\delta}$ for all sufficiently small $\delta>0$ with true margins $\Theta_{\mathrm{family}}(\delta)$. The dimension threshold is exact: Theorem~\ref{thm:24} shows that finite contact multiplicities sum to at most $d-2$.

For nonempty compact $A\subseteq\Theta$, let $N(A,\eps)$ be the minimum effective rank of one catalyst common to its lifted requests. For compact $J\subset\R$ put $J_r=\{s:\dist(s,J)\le r\}$ and $V_J(r)=\Leb(J_r)$.

\begin{theorem}[Uniform compact-request projection law]\label{thm:projection}
For this fixed family, jointly for every nonempty compact $A\subseteq\Theta$ and all sufficiently small $\eps>0$,
\begin{equation}
  \log N(A,\eps)=\Theta_{\mathrm{family}}\!\left(\eps^{-1}\sum_{j=1}^k V_{\pi_j A}(\sqrt\eps)\right),
  \label{eq:projectionlaw}
\end{equation}
and with the calibration $\eps=\delta/\mu$,
\begin{equation}
  \log N(A,\delta/\mu)=\Theta_{\mathrm{family}}\!\left(\delta^{-1}\sum_{j=1}^k V_{\pi_j A}(\sqrt\delta)\right).
  \label{eq:projectiondelta}
\end{equation}
The constants and the threshold are independent of $A$, which may be correlated, disconnected, fractal or margin-dependent. The catalyst attaining the upper bound serves the whole Cartesian hull $\prod_j\pi_j A$ and has a rational replacement of the same rank.
\end{theorem}
The cost is a sum of one-dimensional projection footprints, not a $k$-dimensional volume; sets with the same projections have comparable common log-rank. For a closed box $A=\prod_j J_j$, including singleton coordinates,
\begin{equation}
  \log N(A,\eps)=\Theta_{\mathrm{family}}\!\left(\eps^{-1/2}+\eps^{-1}\sum_j|J_j|\right).
  \label{eq:box}
\end{equation}
The proof is in Appendix~\ref{app:selection}.

Let $V_L^{(k)}(\delta)$ be the minimum peak effective rank of an at-most-$L$ finite menu covering every $p_\theta$. To define expected cost, give $\theta$ the uniform product prior on $\Theta$ and index a finite or countable menu by $\ell$. Let the selected index $Z$ have conditional law $\Pr(Z=\ell\mid\theta)=t_\ell(\theta)$, where the measurable kernels are nonnegative, sum to one, and vanish on incompatible entries. Put $p_\ell=\mathbb E_\theta t_\ell(\theta)$, $q_\ell=\log\rank(c_\ell)$, and $q_Z=q_\ell$ on $\{Z=\ell\}$. Using natural logarithms, define
\[
  H(Z)=-\sum_\ell p_\ell\log p_\ell,\qquad
  E_h^{(k)}(\delta)=\inf_{H(Z)\le h}\mathbb E q_Z,
\]
where the infimum ranges over menus and selectors of finite entropy ($0\log0=0$).

\begin{theorem}[Fixed-family selection laws]\label{thm:menu}
For sufficiently small $\delta>0$, uniformly in every integer $L\ge1$ and every $h\ge0$,
\begin{align}
  \log V_L^{(k)}(\delta)&=\Theta_{\mathrm{family}}\!\left(\delta^{-1/2}+\delta^{-1}L^{-1/k}\right),
  \label{eq:menu}
  \\
  E_h^{(k)}(\delta)&=\Theta_{\mathrm{family}}\!\left(\delta^{-1/2}+\delta^{-1}e^{-h/k}\right).
  \label{eq:entropyselection}
\end{align}
Finite rational menus with deterministic rectangular selectors attain the upper bounds; the lower bounds hold for arbitrary compatibility sets and finite or countable measurable randomized selectors.
\end{theorem}
Appendix~\ref{app:selection} bounds the compatible prior mass of a log-rank-$q$ catalyst by $C(\delta q)^k$. The entropy exponent agrees with the high-rate quantization factor $e^{-rh/k}$ at $r=1$~\cite[Eq.~(12)]{Koch2018}; see also the uniform scalar case~\cite[pp.~2706--2708]{Gyorgy2000}. Gray, Linder, and Li give a Lagrangian formulation for squared error~\cite{Gray2002}. The catalyst-specific inputs are the joint family, exact finite projection coverage, and the unrestricted-selector capacity bound. The entropy law uses the uniform product prior only.

\begin{corollary}[Full-class menu obstruction]\label{cor:fullmenu}
Let $T_L(d,\eta,\delta)$ be the minimum peak rank of an at-most-$L$ menu covering all of $\K_{d,\eta,\delta}$. For $d\ge2k+2$, all $L\ge1$ and sufficiently small $\delta>0$,
\begin{equation}
  \log T_L(d,\eta,\delta)\ge c_{k,d,\eta}\left(\delta^{-1/2}+\delta^{-1}L^{-1/k}\right).
  \label{eq:fullmenu}
\end{equation}
\end{corollary}
\begin{proof}
Every full-class menu covers the constructed family, so Theorem~\ref{thm:menu} applies. Finiteness follows from the whole-class common upper bound. For $k\ge2$ and $L=\lceil\delta^{-1/2}\rceil$, the bound is of order $\delta^{-1+1/(2k)}$, which rules out a uniform full-class upper bound of the form $O(\delta^{-1/2}+\delta^{-1}/L)$.
\end{proof}

\begin{corollary}[Separated Cartesian workload]\label{cor:cartesian}
There are fixed $c_0,C_0>0$ such that, for all sufficiently small $\delta>0$ and $1\le m\le c_0\delta^{-1/2}$, one can choose $m$ contact values separated by at least $C_0\sqrt\delta$ in each $I_j$ and all $M=m^k$ product requests. This fixed workload $W$ has, uniformly for $1\le L\le M$,
\begin{equation}
  \log R_L(W)=\Theta_{\mathrm{family}}\!\left(\delta^{-1/2}(M/L)^{1/k}\right),
  \label{eq:cartesian}
\end{equation}
where $R_L(W)$ is the minimum peak rank of an $L$-entry menu covering $W$. At $m=\Theta(\delta^{-1/2})$ this gives the worst-workload menu lower bound $c\delta^{-1}L^{-1/k}$ on a workload of size $M=\Theta(\delta^{-k/2})$.
\end{corollary}
The proof is in Appendix~\ref{app:selection}. Both selection objectives charge deployed rank only. They exclude stored inventory, preparation, selector implementation, control and pair-description costs. Every selected pure catalyst is returned exactly and without correlations, and the pair-specific LOCC protocol remains free.

\section{Hinge transforms, reserves, and continuity of the margin}\label{app:prelim}
\subsection{Hinge transforms and the relative reserve}
For $(x,y)\in\K_{d,\eta,\delta}$, set $\Delta=\min\{\delta,1\}$ and choose an integer $b\ge\max\{1,\log(1/\eta)\}$. Define
\[
  \begin{gathered}
    P_z(r)=\sum_i z_i^r,\quad H_z(t)=\sum_i(t-z_i)_+,\\
    D=H_y-H_x,\quad \phi(v)=e^{-v}D(e^v),\\
    \ell=\log y_{\min},\quad h=\log y_{\max}.
  \end{gathered}
\]
The endpoint margins give
\[
  \begin{gathered}
    \log(x_{\min}/y_{\min}),\ \log(y_{\max}/x_{\max})\ge\delta,\\
    h-\ell\ge2\delta\ge2\Delta.
  \end{gathered}
\]
Because the vectors have the same number of entries and the same mass, we have $\supp\phi\subseteq[\ell,h]\subseteq[-b,0]$, $|\phi|\le d$, and
\[
  \phi(v)=\sum_i(1-y_i e^{-v})_+-\sum_i(1-x_i e^{-v})_+
\]
The function is therefore $2d$-Lipschitz, since the summand derivatives lie in $[0,1]$. Integrating twice by parts gives
\begin{equation}
  F(r):=\int_{\R}\phi(v)e^{rv}\,dv
  =\frac{P_y(r)-P_x(r)}{r(r-1)}.
  \label{eq:29}
\end{equation}
At $r=0,1$, the removable limits are
\[
  \begin{gathered}
    F(0)=\sum_i\log(x_i/y_i)\ge d\delta,\\
    F(1)=H(x)-H(y)\ge\delta.
  \end{gathered}
\]
Set $A(r)=\int|\phi(v)|e^{rv}\,dv$, $a=\Delta/4$ and $\kappa=\Delta/(32b)$.
\begin{lemma}[Dimension-free relative transform reserve]\label{thm:10}
For every real $r$, $F(r)\ge\kappa A(r)$.
\end{lemma}
\begin{proof}
For $u=(1/d,\ldots,1/d)$, $u\prec z$ implies $H_z\ge H_u$, so $|D|\le H_x+H_y-2H_u$ and
\[
  \begin{aligned}
    A(r)&\le\frac{P_x+P_y-2P_u}{r(r-1)}
    && (r<0\text{ or }r>1),\\
    A(r)&\le\frac{2P_u-P_x-P_y}{r(1-r)}
    && (0<r<1).
  \end{aligned}
\]
For exterior orders, set $s=-r$ or $r-1$. Convexity, the floor and the margin give $1\le P_z/P_u\le e^{sb}$ and $P_y/P_x\ge e^{\Delta s}$. If $s\le1/b$, the numerator is $\ge\Delta sP_x\ge\Delta sP_u$ and the denominator is $\le2P_u(e^{sb}-1)\le4P_usb$. These bounds give $F/A\ge\Delta/(4b)$. Otherwise, the denominator is $\le2P_y$, which yields
\[
  F/A\ge(1-e^{-\Delta/b})/2\ge\Delta/(4b)
\]
since $\Delta/b\le1$.

For $0<r<1$, set $q_0=\min\{r,1-r\}$ and $g=r(1-r)$. The function $f_z=\log(P_u/P_z)\ge0$ vanishes at $0,1$, and its derivative is $f'_z=-\log d-\langle\log z_i\rangle$, where the brackets denote a weighted mean. These facts give $|f'_z|\le b$ and $P_z/P_u\ge e^{-bq_0}$. If $bq_0\le1/2$, the denominator is $\le2P_ubq_0$, and the numerator satisfies
\[
  P_x-P_y\ge P_y\Delta g\ge P_ue^{-1/2}\Delta g
\]
These bounds give $F/A\ge e^{-1/2}\Delta/(4b)>\Delta/(16b)$, since $g\ge q_0/2$. Otherwise, $H_z(t)=dt-\sum_i\min\{z_i,t\}$ implies $|D(t)|\le\sum_i[\min\{x_i,t\}+\min\{y_i,t\}]$. Integrating with
\[
  \int_0^\infty\min\{z,t\}t^{r-2}\,dt=z^r/g
\]
gives $A\le(P_x+P_y)/g$, hence
\[
  F/A\ge\tanh(\Delta g/2)\ge\Delta g/4\ge\Delta/(16b).
\]
Here $g\ge1/(4b)$, and $\tanh s\ge s/2$ on $[0,1]$. All bounds exceed $\kappa$. Continuity covers $0,1$, and the claim holds directly when $A=0$.
\end{proof}

\paragraph{Endpoint domination for truncated exponential windows.}
The margins give $\phi\ge0$ on $[\ell,\ell+\Delta]\cup[h-\Delta,h]$, $\phi\ge a/2$ on $[\ell+a,\ell+2a]$, and $\phi\ge a$ on $[h-2a,h-a]$. Negative values require $v\in[\ell+\Delta,h-\Delta]$. Put
\[
  T=(2/\Delta)\log(128edb/\Delta^2).
\]
For $r\ge T$, the positive mass is $\ge a^2e^{r(h-\Delta/2)}$ and the negative mass is $\le db e^{r(h-\Delta)}$. For $r\le-T$, the corresponding bounds are $(a^2/2)e^{r(\ell+\Delta/2)}$ and $db e^{r(\ell+\Delta)}$. Both positive-to-negative mass ratios are at least four. Lower cutoffs before $h-\Delta$ and upper cutoffs after $\ell+\Delta$, respectively, preserve the selected interval and these bounds. Cutoffs in the endpoint region retain only nonnegative values.

\subsection{Endpoint second moments}
Set $b=1+\lceil\log_2(1/\eta)\rceil\ge2$, so that $\log(2d)\le b$, and put $m=h$. The log coordinates $\lambda_i\in[\ell,m]\subset[-b,0]$ carry signs $\sigma_i=+1$ for the target and $-1$ for the source. Equal count and mass give, for $r>1$ and $s>0$,
\begin{equation}
  \begin{aligned}
    e^{r(v-m)}\phi(v)
    &=\sum_i\sigma_i e^{r(\lambda_i-m)}\\
    &\qquad\times K_r(\lambda_i-v),
  \end{aligned}
  \label{eq:31}
\end{equation}
\begin{equation}
  \begin{aligned}
    e^{-s(v-\ell)}\phi(v)
    &=\sum_i\sigma_i e^{-s(\lambda_i-\ell)}\\
    &\qquad\times K_s^-(v-\lambda_i),
  \end{aligned}
  \label{eq:32}
\end{equation}
where
\[
  \begin{aligned}
    K_r(a)&=(e^{-(r-1)a}-e^{-ra})\mathbf1_{a\ge0},\\
    K_s^-(a)&=(e^{-sa}-e^{-(s+1)a})\mathbf1_{a\ge0}.
  \end{aligned}
\]
Their integrals are $1/[r(r-1)]$ and $1/[s(s+1)]$.
\begin{lemma}[Endpoint-normalized second moments]\label{thm:11}
For every $r\ge2$ and $s\ge2$,
\[
  \begin{aligned}
    \int|\phi(v)|(m-v)^2e^{rv}\,dv
    &\le\frac{40b^2P_y(r)}{r^2r(r-1)},\\
    \int|\phi(v)|(v-\ell)^2e^{-sv}\,dv
    &\le\frac{40b^2P_y(-s)}{s^2s(s+1)}.
  \end{aligned}
\]
\end{lemma}
\begin{proof}
After undoing the endpoint normalization in \eqref{eq:31}, the unsigned terms have integrals $z_i^r/[r(r-1)]$, where $z_i=e^{\lambda_i}$. Convolution gives normalized displacements $W_r=X_r+X_{r-1}$, where the $X_t$ are independent rate-$t$ exponentials. Thus
\[
  \mathbb EW_r^2=\frac2{r^2}+\frac2{(r-1)^2}
  +\frac2{r(r-1)}\le\frac{14}{r^2}.
\]
Since $P_x(r)\le P_y(r)$, the weights $z_i^r/(2P_y(r))$ have mass $\le1$. The inequality $P_y(r)\ge y_{\max}^r$ implies that the weighted tail of $t_i=r\log(y_{\max}/z_i)\ge0$ is $\le\min\{1,2de^{-t}\}$. Layer-cake integration with $L=\log(2d)\le b$ gives
\[
  \sum_i\frac{z_i^r}{2P_y(r)}t_i^2
  \le L^2+2L+2\le\tfrac52b^2.
\]
Using $m-v=t_i/r+W_r$ and $(a+w)^2\le2a^2+2w^2$ bounds the moment by $(5b^2+28)/r^2\le12b^2/r^2$. Restoring the factor $2P_y(r)/[r(r-1)]$ gives the constant 24, and hence 40.

Undoing the endpoint normalization in \eqref{eq:32} likewise gives unsigned integrals $z_i^{-s}/[s(s+1)]$, and the displacements $W_s^-=X_s+X_{s+1}$ have second moment $\le6/s^2$. The weights $z_i^{-s}/(2P_y(-s))$ have mass $\le1$, and $t_i=s\log(z_i/y_{\min})$ has the same tail bound. This gives the constant 16, and hence 40.
\end{proof}
For $r\ge2$, the margin gives
\[
  F(r)\ge\frac{(1-e^{-\Delta(r-1)})P_y(r)}{r(r-1)}.
\]
Thus the ratio of the positive-order moment to $F(r)$ is at most
\[
  \frac{80b^2}{r^2\min\{\Delta(r-1),1\}}.
\]
For $r=-s\le-2$, the bound is $80b^2/[s^2\min\{\Delta s,1\}]$. These moment bounds and the bounded-order reserve remove the logarithmic loss in the common upper bound.

\subsection{Uniform continuity of the margin}
\begin{theorem}[Uniform Lipschitz continuity of the margin]\label{thm:34}
For positive floor $\eta$ and floor-domain pairs,
\[
  \begin{aligned}
    |\Dhat(x,y)-\Dhat(x',y')|
    &\le\frac{2(1+\log(1/\eta))}{\eta}\\
    &\quad\times(\|x-x'\|_1+\|y-y'\|_1).
  \end{aligned}
\]
\end{theorem}
\begin{proof}
Put $A_\eta=\log(1/\eta)$. For $u\in\Delta_d^\eta$, set
\[
  0<q_i=\frac{u_i^{r-1}}{\sum_j u_j^r}\le1/\eta,\qquad
  w_j=\frac{u_j^r}{\sum_k u_k^r}.
\]
Then $\partial_rq_i=q_i(\log u_i-\sum_jw_j\log u_j)$, so
\begin{equation}
  |\partial_rq_i|\le A_\eta/\eta.
  \label{eq:117}
\end{equation}
Using $q_i(1;u)=1$ and \eqref{eq:117}, the single-vector branch gradients, centered on the simplex when needed, satisfy these bounds:
\begin{itemize}[leftmargin=*,nosep]
\item For $r<0$, we have $|-q_i|\le1/\eta$.
\item For $0<r<1$, we have $|(q_i-1)/(1-r)|\le A_\eta/\eta$.
\item For $1<r\le2$, we have $|r(q_i-1)/(r-1)|\le2A_\eta/\eta$.
\item For $r\ge2$, we have $rq_i/(r-1)\le2/\eta$.
\item At $r=0,1$, the gradients are $1/(du_i)$ and $-\log u_i$.
\item At $r=\pm\infty$, the functions $\log u_{\max},\log u_{\min}$ are $1/\eta$-Lipschitz.
\end{itemize}
With $C_\eta=2(1+A_\eta)/\eta$, these gradient bounds give the following estimate uniformly in $r\in\overline\R$:
\[
  \begin{aligned}
    |\Gamma_r(x,y)-\Gamma_r(x',y')|
    &\le C_\eta(\|x-x'\|_1\\
    &\qquad+\|y-y'\|_1).
  \end{aligned}
\]
The inequality $|\min f_r-\min g_r|\le\sup_r|f_r-g_r|$ completes the proof.
\end{proof}

For continuity in compactified $r$, we use
\[
  \begin{gathered}
    L'_u=\sum_iw_i\log u_i,\\
    0\le L''_u=\operatorname{Var}_w(\log u_i)\le A_\eta^2/4
  \end{gathered}
\]
by Popoviciu's inequality. Taylor expansion controls the limits at $0,1$ uniformly. For $r>1$,
\[
  L_u(r)=r\log u_{\max}
  +\log\sum_i(u_i/u_{\max})^r,
\]
whose second term lies in $[0,\log d]$. Hence
\[
  \begin{aligned}
    \left|\Gamma_r(x,y)-\log\frac{y_{\max}}{x_{\max}}\right|
    &\le\frac{A_\eta+\log d}{r-1},\\
    \left|\Gamma_r(x,y)-\log\frac{x_{\min}}{y_{\min}}\right|
    &\le\frac{\log d}{-r}\quad(r<0).
  \end{aligned}
\]
Factoring out the minima gives the second bound. Uniform limits and Lipschitz control give joint continuity on $\Delta_d^\eta\times\Delta_d^\eta\times\overline\R$.

\section{Strictification and the full-class common upper bound}\label{app:common}

\subsection{Quantitative strictification}
Set $G_v(t)=\sum_i(v_i-t)_+$. At equal mass, $a\prec b$ if and only if $G_a\le G_b$. Strictification~\cite[Lemma~4 and Corollary~5]{DaftuarKlimesh2001} uses the identity
\[
  T_k(v)=\min_{t\ge0}\{kt+G_v(t)\}.
\]
\begin{theorem}[Quantitative geometric strictification]\label{thm:12}
Let $a,b\in\Delta_n$, $a_i>0$, $b_i\ge0$, $a\prec b$, and
\[
  \max\left\{\frac{b_{\min}}{a_{\min}},\frac{a_{\max}}{b_{\max}}\right\}\le\theta<\rho<1.
\]
For an integer $m\ge0$ with $\rho^m a_{\max}\le a_{\min}$, set
\[
  q_j=\frac{\rho^j}{\sum_{\ell=0}^m\rho^\ell},\qquad0\le j\le m.
\]
Then
\[
  \begin{aligned}
    &T_k(b\otimes q)-T_k(a\otimes q)\\
    &\quad\ge q_m a_{\min}\min\{\rho-\theta,1-\rho\}>0,\\
    &\hspace{30mm}1\le k<n(m+1).
  \end{aligned}
\]
The vector $b$ may contain zeros, and rational $a,b,\theta,\rho$ give a rational certificate.
\end{theorem}
\begin{proof}
Put $D(t)=G_b(t)-G_a(t)\ge0$. Since all entries of $a$ are at least $a_{\min}$, equal total mass gives
\[
  D(t)=\sum_i(t-b_i)_+\ge t-b_{\min}
  \quad(\rho a_{\min}\le t\le a_{\min}).
\]
Consequently $D(t)\ge(\rho-\theta)a_{\min}$ on this interval. For $a_{\max}\le t\le a_{\max}/\rho$, one has
\[
  D(t)=G_b(t)\ge b_{\max}-t
  \ge b_{\max}(1-\theta/\rho)\ge(\rho-\theta)a_{\min}.
\]
The last inequality uses $b_{\max}\ge a_{\min}$ and $\rho<1$.
For $A=a\otimes q$ and $B=b\otimes q$,
\[
  G_B(t)-G_A(t)=\sum_{j=0}^m q_j D(t/q_j).
\]
The scaled closed intervals $[q_j\rho a_{\min},q_j a_{\min}]$ meet consecutively because $q_{j+1}=\rho q_j$, and their union is $[\rho q_m a_{\min},q_0a_{\min}]$. Similarly, the intervals $[q_j a_{\max},q_j a_{\max}/\rho]$ have union $[q_m a_{\max},q_0 a_{\max}/\rho]$. The assumption on $m$ makes these two unions overlap. All summands in the hinge gap are nonnegative, and throughout the combined interval at least one satisfies the preceding lower bound. Thus
\begin{equation}
  \begin{gathered}
    G_B(t)-G_A(t)\ge q_m a_{\min}(\rho-\theta),\\
    \rho A_{\min}\le t\le A_{\max}/\rho.
  \end{gathered}
  \label{eq:38}
\end{equation}
Fix $1\le k<n(m+1)$ and choose a minimizing threshold $t\in[B_{k+1}^\downarrow,B_k^\downarrow]$ in $T_k(B)=kt+G_B(t)$. If $t$ lies in the interval in \eqref{eq:38}, the threshold formula for $A$ proves that its prefix slack is at least $q_m a_{\min}(\rho-\theta)$. If $t<\rho A_{\min}$, put $\ell=n(m+1)-k\ge1$. The bottom $\ell$ entries of $B$ are at most $t$, whereas every entry of $A$ is at least $A_{\min}$. Hence
\[
  T_k(B)-T_k(A)\ge\ell(A_{\min}-t)\ge(1-\rho)A_{\min}.
\]
If $t>A_{\max}/\rho$, the top $k$ entries of $B$ are at least $t$ and every entry of $A$ is at most $A_{\max}$, so
\[
  \begin{aligned}
    T_k(B)-T_k(A)&\ge k(t-A_{\max})\\
    &\ge(\rho^{-1}-1)A_{\max}\ge(1-\rho)A_{\min}.
  \end{aligned}
\]
Together these cases give the claim, including target-zero tails and all plateau prefixes.
\end{proof}
\begin{corollary}[Explicit rational class slack]\label{thm:13}
Let $c_0$ be a positive rational catalyst that works weakly on $\K_{d,\eta,\delta}$, with positive rational $\eta,\delta$. Set
\[
  \theta_\delta=\frac1{1+\delta},\quad
  \rho_\delta=\frac1{1+\delta/2},\quad
  \kappa_0=\frac{(c_0)_{\max}}{(c_0)_{\min}},
\]
For $m\ge0$ with $\rho_\delta^m\kappa_0/\eta\le1$, take $q$ as above and $c=c_0\otimes q$. Then
\[
  \begin{gathered}
    \sigma_{\rm exp}=\eta(c_0)_{\min}q_m
    \min\{\rho_\delta-\theta_\delta,1-\rho_\delta\},\\
    s_c(x,y)\ge\sigma_{\rm exp}>0
    \qquad((x,y)\in\K_{d,\eta,\delta}).
  \end{gathered}
\]
\end{corollary}
\begin{proof}
The inequality $\log(1+\delta)<\delta$ gives $e^{-\delta}<\theta_\delta<\rho_\delta<1$. For $a=x\otimes c_0$ and $b=y\otimes c_0$, the endpoint ratios are $\le e^{-\delta}$, while $a_{\min}\ge\eta(c_0)_{\min}$ and $a_{\max}/a_{\min}\le\kappa_0/\eta$. The result follows from Theorem~\ref{thm:12}.
\end{proof}

\subsection{A uniform profile and its reserve}
We use the notation of Appendix~\ref{app:prelim}, with $[\ell,m]=[\log y_{\min},\log y_{\max}]$. For a single pair, hinge transforms and positive multipliers are established tools in catalytic majorization~\cite{Turgut2007,Klimesh2007,Pereira2013}. Nonnegative convolution multipliers were studied by Diamond and Ess\'en~\cite{Diamond1978}; Mu et al.\ use tangency and truncation for a fixed pair of distributions~\cite[Theorem~6 and Appendix~A.1, preprint version]{Mu2024}. Here we construct one profile for the entire margin class and bound the rank after discretization.
\begin{theorem}[Full-real-class common upper]\label{thm:14}
Let $d\ge2$, $0<\eta\le1/d$, $\delta>0$, and
\[
  b=1+\lceil\log_2(1/\eta)\rceil,\qquad \Delta=\min\{\delta,1\}.
\]
One strictly positive rational catalyst $c$, depending only on these class parameters, works exactly for every real pair in $\K_{d,\eta,\delta}$ and satisfies
\[
  \log\rank(c)=O(b^3/\Delta).
\]
For rational class parameters of total binary length $B$, a parameter-only exact compiler returns grouped rational coordinates, binary positive integer multiplicities and a uniform rational ordinary-prefix reserve. It has $O(db^{10}\Delta^{-6})$ groups, $O(b^3\Delta^{-1})$ multiplicity bits, and
\[
  O\bigl(db^7\Delta^{-4}W_0+b^3\Delta^{-2}B\bigr)
\]
coordinate and reserve bits, where $W_0=1+\log(db/\Delta)$. Compilation is polynomial jointly in $d,B,\Delta^{-1}$ with absolute degrees and outputs a grouped representation.
\end{theorem}
Set $C=2^{40}$, $\kappa=\Delta/(32b)$, $h_b=\kappa/(Cb^2)$, $R=64b/\Delta$, and
\[
  \begin{aligned}
    m_\Delta(r)&=
    \begin{cases}
      \dfrac{\min\{\Delta(|r|-1),1\}(|r|-4)^2}{Cb^2},&|r|>4,\\
      0,&|r|\le4,
    \end{cases}
    \\
    h(r)&=\max\{h_b,m_\Delta(r)\},\\
    D_0&=\int_0^R\frac{dr}{h(r)},\qquad
    E_0=\int_0^R\frac{r\,dr}{h(r)},\\
    L_0&=2b+2D_0,\qquad E=bR+E_0.
  \end{aligned}
\]
On $[0,L]$, with $L\ge L_0$, the profile $w$ starts with constant log slope $R$ over a pad of width $b$. The log slope then decreases to zero according to $r'=-h(r)$. After an optional plateau, the reflected portion takes the log slope to $-R$, followed by a final pad of width $b$. Normalized by $\max w=1$, the profile $w$ is log-concave and satisfies $\min w=e^{-E}$ and $|(\log w)'|\le R$.
\begin{lemma}[Quadratic tangent deficit on a support window]\label{thm:15}
For $u_0,u\in[0,L]$, $|u-u_0|\le b$, and log slope $r$ at $u_0$,
\[
  0\le1-\frac{w(u)}{w(u_0)e^{r(u-u_0)}}\le4h(r)|u-u_0|^2.
\]
\end{lemma}
\begin{proof}
On uncapped tails, differentiation using $\Delta(|r|-4)\le\min\{\Delta(|r|-1),1\}$ gives $|m'_\Delta|\le3\sqrt{m_\Delta}/(\sqrt Cb)$, with constant two on capped tails. Thus $\sqrt h$ is globally $\gamma=3/(2\sqrt Cb)$-Lipschitz. For $a=\sqrt{h(r)}$, the bound $|r'|\le h$ gives
\[
  \sqrt{h(r(u))}\le\frac{a}{1-\gamma a|u-u_0|}
\]
while the denominator is positive. Within distance $\min\{b,1/(2a)\}$, curvature integration gives a remainder $\le h(r)|u-u_0|^2$. Beyond that distance, the deficit is $\le1\le4h(r)|u-u_0|^2$. Log concavity gives nonnegativity.
\end{proof}
On $[0,8]$, $1/h\le32Cb^3/\Delta$; for $r\ge8$,
\[
  \frac1{h(r)}\le\frac{8Cb^2}{r^2\min\{\Delta r,1\}}.
\]
Splitting at $1/\Delta$ gives $D_0,E_0=O(Cb^3/\Delta)$. The capped energy is $\le8Cb^2\log(64b)\le24Cb^3$, and the pad energy is $64b^2/\Delta$. Thus
\[
  L_{\rm up}=E_{\rm up}=2^{12}Cb^3/\Delta
\]
dominates each of $L_0,E$.

For a full window, we take the tangent at the right endpoint if the slope there is nonnegative, at the left endpoint if the slope there is nonpositive, and at a maximum otherwise. Lemma~\ref{thm:10} bounds the baseline error by $4h_bb^2A(r)\le4F(r)/C$. Lemma~\ref{thm:11} and the exterior margin bound the tail error by $320F(r)/C$, since $(|r|-4)^2/r^2\le1$ and $\min\{\Delta(|r|-1),1\}\le\min\{\Delta|r|,1\}$. As $h\le h_b+m_\Delta$ and $A_w$ is at most its tangent integral, we obtain
\begin{equation}
  \begin{aligned}
    I(t)&:=\int\phi(v)w(v-t)\,dv\ge\frac\kappa2 A_w(t),\\
    A_w(t)&=\int|\phi(v)|w(v-t)\,dv.
  \end{aligned}
  \label{eq:42}
\end{equation}
A truncated window meets a single pad, since $L\ge2b$. The tilt on that pad is $\pm R$. At distance $z$ inward from the endpoint, we have $|\phi|\le2dz$ and $\phi\ge z/2$ for $z\le\Delta$. Since $R\Delta=64b\ge128$, the positive cap mass is $\ge1/(8eR^2)$, and the negative mass is $\le$
\[
  2d\int_\Delta^\infty ze^{-Rz}\,dz
  =\frac{2d}{R^2}(1+R\Delta)e^{-R\Delta}.
\]
The negative-to-positive mass ratio is $<1/4$, since $d\le e^b$ and $b\ge2$. Endpoint domination in Appendix~\ref{app:prelim} preserves this bound before the cap, while values within the cap are nonnegative. Hence \eqref{eq:42} holds on dangerous truncations.

\subsection{Rational grid, integer counts and strictification}
Choose
\[
  \begin{gathered}
    a=\Delta/4,\quad V=1+\lceil2E_{\rm up}\rceil,\quad w_*=2^{-V},\\
    \mu_0=\kappa a^2w_*/16,\quad
    s_0=\min\{a,(1+R)^{-1}\},\\
    \beta=s_0^2/64,\quad
    J_{\rm var}=2db/\beta+R,\quad
    m_g=\lceil16J_{\rm var}/\kappa\rceil,\\
    q=1+1/m_g,\quad\lambda=\log q,\quad
    N=\lceil2m_gL_{\rm up}\rceil,\\
    L'=N\lambda,\quad L=2L_{\rm up}+1,\quad
    Q=\lceil16dL/\mu_0\rceil.
  \end{gathered}
\]
Then $L_{\rm up}\le L'\le L$ and $\lambda J_{\rm var}\le\kappa/16$. We construct $w$ on $[0,L']$. Dangerous windows $\ell+\Delta-(N-1)\lambda\le t<m-\Delta$ retain a width-$a$ endpoint interval, which gives $I\ge\mu_0$. Monotone weights attain their maximum at a positive endpoint. Otherwise, the zero-slope deficit gives endpoint weights $\ge e^{-1}w_{\max}$. At inward distances $[s_0/2,s_0]$, we have $\phi\ge s_0/4$ and $w\ge e^{-2}w_{\max}$, since $Rs_0\le1$. It follows that
\[
  \begin{gathered}
    A_w\ge\beta w_{\max},\\
    \int|(\phi(t+u)w(u))'|\,du
    \le2dbw_{\max}+RA_w\le J_{\rm var}A_w.
  \end{gathered}
\]
Choose rational $r_j\in[0,1]$ with $|r_j-w(j\lambda)|\le1/(2Q)$ for $0\le j<N$, and set $n_j=\max\{1,\lceil Qr_j\rceil\}$. Then $1\le n_j\le Q$ and $|n_j/Q-w(j\lambda)|\le2/Q$. Absolute continuity bounds the exact and rounded left sums by
\[
  \begin{gathered}
    |S_0-I|\le\lambda J_{\rm var}A_w\le I/8,\\
    |S_1-S_0|\le2dL'/Q\le\mu_0/8.
  \end{gathered}
\]
Thus $S_1>0$ on dangerous windows, and elsewhere the samples are nonnegative. Normalizing $n_j$ copies of $q^{-j}$ gives a rational catalyst $c_0$ that is weakly common, since $e^t\sum_jn_j\phi(t+j\lambda)\ge0$ for all $t$.

Set $\theta=(1+\Delta)^{-1}$ and $\rho=(1+\Delta/2)^{-1}$. We take the least $M\ge0$ satisfying $\rho^M q^{N-1}/\eta\le1$, and put $Z=\sum_jn_jq^{-j}$ and $g_j=\rho^j/\sum_{l=0}^M\rho^l$. Theorem~\ref{thm:12} gives $c=c_0\otimes g$ and the rational uniform reserve
\[
  s_c(x,y)\ge\eta\frac{q^{-(N-1)}}Z g_M
  \min\{\rho-\theta,1-\rho\}>0.
\]

\paragraph{Certified weights and compiler widths.}
The energy $\int r\,dr/h(r)$ determines the weights. Switches are rational or algebraic of degree $\le3$, and partial-fraction primitives admit certified series evaluation. Monotone bisection inverts the travel integral $\int_r^R ds/h(s)$, with errors controlled by continuity and the $R$-Lipschitz modulus. The bounds
\[
  \begin{aligned}
    m_g&=O(db^4\Delta^{-3}),&N&=O(db^7\Delta^{-4}),\\
    M&=O(b^3\Delta^{-2}),&\log Q&=O(b^3\Delta^{-1})
  \end{aligned}
\]
give rank $\le NQ(M+1)$, proving the rank law. The grouped representation has $N(M+1)=O(db^{10}\Delta^{-6})$ groups and $O(b^3\Delta^{-1})$ multiplicity bits. Common-denominator numerators need $O(N\log m_g+\log Q+\log N)$ bits. Strictification adds $O(MB+\log M)$, proving the coordinate and reserve widths and polynomial compilation. Factor-two rational relaxation preserves the real-parameter rank law.

\section{The uniform individual upper bound}\label{app:individual}
\begin{theorem}[Uniform full-class individual upper]\label{thm:16}
For fixed $d\ge4$ and $0<\eta<1/d$, every pair in $\K_{d,\eta,\delta}$ has a finite positive catalyst with $\log\rank(c)\le C_{d,\eta}\delta^{-1/2}$ for all sufficiently small $\delta>0$. A positive rational witness of the same rank exists.
\end{theorem}
Put $B=\log(1/\eta)$ and $L_\delta=1+\log(1/\delta)$, with $0<\delta\le\delta_0\le1$. Constants depend only on $d,\eta$ unless specified. We use
\[
  \mathcal Lf(z)=\int_\R f(v)e^{zv}\,dv,\qquad
  \mathcal L(Df)(z)=-z\mathcal Lf(z),
\]
natural logarithms, and the convention that empty convolution products are $\delta_0$.

\subsection{Signed hinge and root budget}
For $\widehat H_u(t)=\sum_i(u_i-t)_+$, set
\[
  \begin{aligned}
    \phi(v)&=e^{-v}[\widehat H_y(e^v)-\widehat H_x(e^v)],\\
    P(z)&=P_z(y)-P_z(x),\qquad F(z)=\frac{P(z)}{z(z-1)}.
  \end{aligned}
\]
Equal counts and masses make the signed hinge compactly supported. Integration and continuation yield $\mathcal L\phi=F$, $F(0)=d\Gamma_0$, and $F(1)=\Gamma_1$. The margin gives $F|_\R>0$.

For $\ell=\log y_{\min}$ and $m=\log y_{\max}$, the source extremes lie in $(e^\ell,e^m)$. The support satisfies $\supp\phi=[\ell,m]\subset[-B,0]$, and we have
\[
  m-\ell\ge2\delta,\quad
  \|\phi\|_\infty+\operatorname{Lip}(\phi)\le C_{d,\eta}.
\]
For $0<t\le c\delta$, the endpoint bounds are
\begin{equation}
  \begin{aligned}
    \phi(\ell+t)&\ge1-e^{-t}\ge t/2,\\
    \phi(m-t)&\ge e^t-1\ge t.
  \end{aligned}
  \label{eq:46}
\end{equation}
The lower- and upper-hinge differences agree, so only positive target terms contribute before $x_{\min}$ or after $x_{\max}$, including ties.

On every fixed compact real interval,
\begin{equation}
  F(a)\ge c_{d,\eta}\delta.
  \label{eq:47}
\end{equation}
On $[-2,2]$, this follows from
$P_a(x)/P_a(y)\le e^{-\delta|a|}$ for $a<0$,
$P_a(y)/P_a(x)\le e^{-\delta a(1-a)}$ for $0<a<1$,
and $P_a(x)/P_a(y)\le e^{-\delta(a-1)}$ for $1<a\le2$,
together with $1-e^{-u}\ge cu$, the floor bounds, and the removable values. Compact support bounds the complex derivatives.
For raw values $e^{u_r}$ with counts $n_r\in\N$,
\begin{equation}
  \phi_{x\otimes c,y\otimes c}(v)=\sum_r n_r\phi(v-u_r).
  \label{eq:48}
\end{equation}
The target hinge expands as $\sum_r n_re^{u_r}\widehat H_y(e^{v-u_r})$. Normalization translates $v$.

\begin{lemma}[Complete conic root budget]\label{thm:17}
For $0<\theta\le\min\{1/8,\pi/[3\log(4d)]\}$, $F$ has finitely many zeros in $|\Im z|\le\theta(1+|\Re z|)$. Their conjugate pairs $a_j\pm ib_j$, $b_j>0$, satisfy
\begin{equation}
  \begin{gathered}
    J\le CL_\delta^2,\qquad |a_j|+b_j\le C/\delta,\\
    b_j\ge c\sqrt\delta(1+|a_j|),\\
    S:=\sum_j\frac{1+|a_j|}{b_j}\le C\delta^{-1/2}.
  \end{gathered}
  \label{eq:49}
\end{equation}
Counts include multiplicity.
\end{lemma}
\begin{proof}
\textit{Endpoint cutoff.}
We factor out $y_{\max}^z$ for $a\ge2$. One target term is $1$.
For $t_i=\log(y_{\max}/y_i)$, the conditions $\cos(bt_i)<0$ and $|b|/a\le3\theta/2$ imply that the term has modulus $\le e^{-\pi/(3\theta)}$.
The target real part is therefore $\ge1-de^{-\pi/(3\theta)}\ge3/4$. The source terms have total modulus $\le de^{-\delta a}$, which is $\le1/4$ once $a\ge\log(4d)/\delta$, so there is no conic zero beyond that abscissa.
For the reflected bound, we factor out $y_{\min}^z$ for $a\le-2$.

\textit{Jensen shells.}
For $G=y_{\max}^{-z}P$, $|G|\le2d$ on $\Re z\ge0$ and $G(a)\ge1-e^{-\delta(a-1)}$ for $a>1$.
For the conic shell $A\le\Re z\le3A/2$, $A\ge2$, put $a_0=5A/4$.
The displacements are $\le A/4,2\theta A$, placing the shell in $D(a_0,a_0/3)$.
Jensen's formula with outer disk $D(a_0,2a_0/3)\subset\{\Re z>0\}$ gives
\begin{equation}
  \begin{aligned}
    n_A&\le\frac{\log(2d)-\log(1-e^{-\delta(a_0-1)})}{\log2}\\
    &\le C_d[1+\log_+(1/(\delta A))].
  \end{aligned}
  \label{eq:50}
\end{equation}
Since $a_0-1\ge3A/4$, the shells $A_j=2(3/2)^j$ up to the cutoff give $O(L_\delta^2)$ roots. Reflection uses $G_-=e^{\ell z}P(-z)$.
For the middle region $|a|\le2$, $|b|\le3\theta$, we use a larger fixed disk centered at $1/2$, boundedness of $F$, and
\[
  \begin{aligned}
    F(1/2)&=4[P_{1/2}(x)-P_{1/2}(y)]\\
    &\ge4P_{1/2}(x)(1-e^{-\delta/4})\ge\delta/2.
  \end{aligned}
\]
Jensen's formula gives $O(L_\delta)$ roots in the middle region. The zeros $0,1$ were removed from $P$.

\textit{Angle bound.}
At a root with $a\ge2$, real parts and $1-\cos u\le u^2/2$ give
\[
  \begin{aligned}
    1-e^{-\delta(a-1)}&\le G(a)\\
    &\le\frac{b^2}{2}\sum_{u\in x,y}(u/y_{\max})^a
    [\log(u/y_{\max})]^2\\
    &\le\frac{4d}{e^2a^2}b^2,
  \end{aligned}
\]
since $\sup_{t\ge0}t^2e^{-at}=4/(e^2a^2)$. Reflection gives
\begin{equation}
  |b|\ge c_d|a|\sqrt{\min(\delta|a|,1)}
  \quad(|a|\ge2).
  \label{eq:51}
\end{equation}
For $|a|\le2$, $F(a+ib)=0$ gives
$F(a)=\int\phi(v)e^{av}(1-\cos(bv))\,dv\le C_{d,\eta}b^2$.
Together with \eqref{eq:47}, this gives the third bound in \eqref{eq:49}.

\textit{Strip count.}
Let $p=\sum_{j=1}^n c_je^{\lambda_jz}$, with distinct real $\lambda_j$ of span $\le B$, real $c_j\ne0$, $n\le2d$.
For generic $H$, choose $\kappa$ so that
$\Im(e^{-i\kappa}p(x\pm iH))$ are nonzero exponential sums.
Rolle's theorem, after division by the extreme exponential, gives $\le n-1$ real zeros,
with multiplicity, on each line.
Between crossings, a length-$\pi$ argument interval bounds the horizontal net increments by $n\pi$.
Extreme-term domination on far vertical sides gives limiting upward increments
$2H\lambda_n,2H\lambda_1$, uniformly for $|\Im z|\le H$.
The argument principle gives $\#\{|\Im z|<H:p(z)=0\}\le n+BH/\pi$.
For nongeneric $H$, choosing a generic height in $(H,H+1)$ gives
\begin{equation}
  \begin{aligned}
    N(H)&:=\#\{F(a+ib)=0:0<b\le H\}\\
    &\le C_0+C_1H,\\
    C_0&=2d+B/\pi,\qquad C_1=B/\pi.
  \end{aligned}
  \label{eq:52}
\end{equation}
We merge or cancel terms with equal exponents. Counting the roots of $P$ at $0,1$ still gives an upper bound for the roots of the quotient.

\textit{Weighted summation.}
In tail shells $\delta A\le1$, \eqref{eq:51} and the cone give
$b_{\min}=c\sqrt\delta A^{3/2}\le b\le b_{\max}=2\theta A$.
With $N_A(t)=\#\{b\le t\}$, the layer-cake formula and \eqref{eq:52} give, for nonempty shells,
\[
  \begin{aligned}
    \sum_{\rm shell}b^{-1}
    &=\frac{n_A}{b_{\max}}
    +\int_{b_{\min}}^{b_{\max}}\frac{N_A(t)}{t^2}\,dt\\
    &\le\frac{C_0}{b_{\min}}
    +C_1[1+\log(b_{\max}/b_{\min})].
  \end{aligned}
\]
The weighted cost is $C[\delta^{-1/2}A^{-1/2}+AL_\delta]$.
At $T=\delta^{-1/3}$, shells $A<T$ sum to
$C[\delta^{-1/2}+\delta^{-1/3}L_\delta]$.
For $T\le A\le1/\delta$, multiplying the count in \eqref{eq:50} by the per-root cost
$C\delta^{-1/2}A^{-1/2}$ and summing over shells gives
$C\delta^{-1/2}T^{-1/2}L_\delta=C\delta^{-1/3}L_\delta$.
The cutoff bounds the number of shells, their root counts, and their cost for $\delta A\ge1$;
\eqref{eq:52} gives middle cost $O(\delta^{-1/2})$.
The bound $\sup\delta^{1/6}L_\delta<\infty$ completes the summation. The cutoff, strip, and angle bounds handle compact $\delta$ ranges.
\end{proof}

\subsection{Uniform-power residual smoothing}
For background on nonnegative convolutions, see Diamond and Ess\'en~\cite{Diamond1978}. Here we bound both the number of smoothing steps and the positive margin left for discretization.
\begin{lemma}[Uniform-power residual smoothing]\label{thm:18}
Fix $B>0$, sufficiently small $\theta>0$, and continuous real $f$ with exact support $[\ell,m]\subset[-B,0]$. Suppose $R=\mathcal Lf>0$ on $\R$, zero-free in $|\Im z|\le\theta(1+|\Re z|)$. For $K,\nu\ge1$, integer $p\ge1$, $0<w\le\min\{1/8,(m-\ell)/8\}$, $c_{\rm end}\ge e^{-K}$, assume
\[
  \begin{gathered}
    \|f\|_1\le e^K,\\
    e^{-ma}R(a)\ge e^{-K}(1+a)^{-\nu}\quad(a\ge0),\\
    e^{-\ell a}R(a)\ge e^{-K}(1+|a|)^{-\nu}\quad(a\le0),\\
    f(\ell+t),f(m-t)\ge c_{\rm end}t^p\quad(0<t\le w).
  \end{gathered}
\]
For $u=\mathbf1_{[0,1]}$ there is an integer
\begin{equation}
  M\le C_{B,\theta}\left[K+(p+\nu+2)
  \log\left(2+\frac{K+p+\nu}{w}\right)\right]
  \label{eq:54}
\end{equation}
such that $q=f*u^{*M}$ is strictly positive on $(\ell,m+M)$,
\begin{equation}
  \begin{gathered}
    q(t)\ge e^{-C_{B,\theta}M\log(2+M/w)}\\
    (\ell+w/2\le t\le m+M-w/2),
  \end{gathered}
  \label{eq:55}
\end{equation}
and, for $0<z\le w$,
\begin{equation}
  q(\ell+z),q(m+M-z)\ge
  \frac{c_{\rm end}p!}{(p+M)!}z^{p+M}.
  \label{eq:56}
\end{equation}
Constants depend only on $B,\theta$.
\end{lemma}
\begin{proof}
Put $W(z)=(e^z-1)/z$, $W(0)=1$, $\lambda=\log W$ near $\R$, and $h_a=1+|a|$. For absolute $c,C>0$, small $\eps>0$ (a fixed fraction of $\theta$), and $\rho<1$, we have
\[
  \begin{gathered}
    c/h_a^2\le\lambda''(a)\le C/h_a^2,\\
    |\lambda''(a+iv)|\le C/h_a^2\quad(|v|\le\eps h_a),\\
    |\lambda'''(a+iv)|\le C/h_a^3\quad(|v|\le\eps h_a),\\
    |W(a+iv)/W(a)|\le e^{-cv^2/h_a^2}\quad(|v|\le\eps h_a),\\
    \sup_{|v|\ge\eps h_a}|W(a+iv)/W(a)|\le\rho,\\
    |W(a+iv)/W(a)|\le Ch_a/|v|\quad(v\ne0).
  \end{gathered}
\]
The positive tilted-uniform variance $\lambda''$ equals $1/12$ at zero and is $\asymp a^{-2}$ at infinity.
We use reflection $W(-z)=e^{-z}W(z)$, analyticity off $2\pi i\mathbb Z\setminus\{0\}$,
and $\lambda(z)=z-\log z+\log(1-e^{-z})$ on $\Re z\ge1$. Taylor expansion gives local decay.
For bounded tilts, the nonlattice property gives the gap and uniform decay.
For $a\to+\infty$, $v=ar$, the modulus tends locally uniformly for $r\ne0$
to $(1+r^2)^{-1/2}$ with exponentially small numerator error.
The direct formula controls large $r$, and reflection handles $a<0$.
We split the tail at $C'h_a$, with $C'>2C$, using half the power for integration and half for the gap. For $M\ge4$, this gives
\begin{equation}
  \int_{|v|\ge\eps h_a}|W(a+iv)/W(a)|^M\,dv
  \le Ch_a\rho^{M/2}.
  \label{eq:58}
\end{equation}

\textit{Scaled logarithm.}
On the zero-free disk $D(a,c_\theta h_a)$, $e^{-mz}R(z)$ has modulus $\le e^K$ and center $\ge e^{-K}h_a^{-\nu}$ for $a\ge2$.
We use $e^{-\ell z}R(z)$ for $a\le-2$ and absorb $e^{CB}$ in the middle.
The Borel--Carath\'eodory and Cauchy estimates give, for $g=\log R$,
\[
  \begin{gathered}
    |g^{(j)}(a+iv)|\le
    C_{B,\theta}(K+\nu\log h_a)h_a^{-j},\\
    j=2,3,\qquad |v|\le\eps h_a.
  \end{gathered}
\]
The first-derivative bound holds after endpoint factorization. At all frequencies, we have
\begin{equation}
  |R(a+iv)|/R(a)\le e^{2K}h_a^\nu.
  \label{eq:60}
\end{equation}

\textit{Degree and saddle window.}
Set $A_*=C_*M/w$ and require
\begin{equation}
  M\ge C_*[K+(p+\nu+2)\log(2+M/w)].
  \label{eq:61}
\end{equation}
For $D=K+p+\nu$, choose $M=\lceil CH_0\rceil$,
$H_0=K+(p+\nu+2)\log(2+D/w)\le C'D\log(2+D/w)$.
Then $\log(2+M/w)\le C''\log(2+D/w)+\log(C'''C)$, so sufficiently large
$C$ gives \eqref{eq:61} and \eqref{eq:54}.
With the cone and kernel constants and $\eps$ fixed, we choose $T_0$ and then $M_0$ with
$CT_0^3/\sqrt{M_0}<1/100$, $T_0/\sqrt{M_0}<\eps$,
before fixing the outer-tail coefficient and choosing $C_*$ to ensure $M\ge M_0$.
For $|a|\le A_*$ put $K_*=K+\nu\log(1+A_*)$. Then $M\ge CK_*$ and
\[
  V(a):=g''(a)+M\lambda''(a)
  \in[cM/h_a^2,CM/h_a^2].
\]
Thus $t=g'+M\lambda'$ is strictly increasing there.

\textit{Positive core and tails.}
By \eqref{eq:58} and \eqref{eq:60}, Fourier inversion is absolute. At $t=t(a)$,
\[
  \begin{aligned}
    \frac{q(t)e^{at}}{R(a)W(a)^M}
    &=\frac1{2\pi}\int_\R\frac{R(a+iv)}{R(a)}\\[-2pt]
    &\quad\times\left(\frac{W(a+iv)}{W(a)}\right)^M e^{-ivt}\,dv.
  \end{aligned}
\]
Cancellation of the linear terms leaves the core logarithm
$-V(a)v^2/2+E$, $|E|\le C(M+K_*)|v|^3/h_a^3$.
For $|v|\le T_0h_a/\sqrt M$, we have $|E|<1/100$, giving real part
$\ge0.98e^{-V(a)v^2/2}$ and integral $\ge ch_a/\sqrt M$.
For $T_0h_a/\sqrt M\le|v|\le\eps h_a$, local kernel decay and the real logarithmic remainder give modulus $\le e^{-cMv^2/h_a^2}$.
For sufficiently large $T_0$, this integral is $\le1/4$ of the core contribution.
The far integral is $\le Ch_ae^{2K_*}\rho^{M/2}$, so under the degree
condition it contributes another $\le1/4$ of the core. Thus
\begin{equation}
  q(t(a))\ge cR(a)W(a)^Me^{-at(a)}h_a/\sqrt M>0.
  \label{eq:64}
\end{equation}
First-derivative and uniform-kernel estimates give
$g(a)-ag'(a)\ge-C[K+\nu\log h_a]$ and
$\lambda(a)-a\lambda'(a)\ge-C\log(2+|a|)$.
Hence \eqref{eq:55} holds on the saddle image.

\textit{Endpoint first moments and coverage.}
At $A=A_*\ge8/w$, $d_0=w/8$, put
\[
  \begin{gathered}
    U=\int_0^{d_0}f(m-v)e^{-Av}\,dv,\\
    V_{\rm tail}=\int_{d_0}^{m-\ell}f(m-v)e^{-Av}\,dv,\\
    H=e^{-mA}R(A)=U+V_{\rm tail}.
  \end{gathered}
\]
Integrating over $[0,1/A]$ gives
$U\ge P_0=c_{\rm end}e^{-1}/[(p+1)A^{p+1}]$
and $|V_{\rm tail}|\le E_0=e^Ke^{-Aw/8}$.
For $N_0=\int_0^{m-\ell}vf(m-v)e^{-Av}\,dv$,
\[
  N_0\le d_0H+(B+d_0)E_0,\qquad H\ge P_0-E_0.
\]
Hence $m-g'(A)\le d_0+(B+d_0)E_0/(P_0-E_0)<w/4$ if
$E_0/P_0\le w/[100(B+1)]$. Since $c_{\rm end}\ge e^{-K}$,
\[
  \log(E_0/P_0)\le
  2K+1+\log(p+1)+(p+1)\log A-Aw/8.
\]
The degree condition and $A=C_*M/w$ make the ratio small enough, accounting for the $\log(1/w)$ term in the required bound.
Reflection gives $g'(-A_*)\le\ell+w/4$.
With $\lambda'(A_*)\ge1-1/A_*$, $\lambda'(-A_*)\le1/A_*$, we obtain
\[
  t(A_*)\ge m+M-w/3,\qquad t(-A_*)\le\ell+w/3.
\]
The saddle image covers $[\ell+w/2,m+M-w/2]$. The remaining endpoint intervals sample positive $f$, with $u^{*M}>0$ on $(0,M)$.
For $0<z\le w<1$, we have $u^{*M}(z)=z^{M-1}/(M-1)!$; beta integration gives \eqref{eq:56} and exact support.
\end{proof}

\subsection{Instantiation and sine transfer}
We extract all closed-cone pairs by setting
\begin{equation}
  Q(s)=\prod_{j=1}^J[(s-a_j)^2+b_j^2],\qquad R=F/Q.
  \label{eq:65}
\end{equation}
Then $R$ is entire, positive on $\R$, and zero-free in the cone. Also,
$Q(-D)=\prod_j[(D+a_j)^2+b_j^2]$.
Green functions of $(D+a)^2+b^2$ are $e^{-at}\sin(bt)/b$ on $t\ge0$
and its negative on $t\le0$, both with derivative jump $+1$.
Root moments cancel opposite tails, preserving multiplicities and giving the unique compact $f$ with $\mathcal Lf=F/Q$, $Q(-D)f=\phi$.
We choose the causal Green function for $a\ge0$ and the anti-causal one otherwise.
Since $|\sin(bt)|/b\le|t|$, the $L^1$ norms over the integration intervals are $\le a^{-2}\le1$ for $|a|\ge1$ and $\le e^BB^2/2$ otherwise, since the intervals have length $\le B$. Thus
\[
  \begin{gathered}
    \|f\|_\infty\le C_B^J\|\phi\|_\infty,\\
    \log(1+\|f\|_1)\le C_B(J+1).
  \end{gathered}
\]
For $J\ge1$, the order-$2J$ causal solution is
$t^{2J-1}/(2J-1)!$ times the normalized simplex average of
$\exp(-\sum_i r_it_i)$, with roots $r_i$, $t_i\ge0$, $\sum_i t_i=t$.
Since $|\sum_i r_it_i|\le\max_i|r_i|t\le Ct/\delta$, the average is within $1/2$ of $1$ for $t\le c\delta$; even order gives the same anti-causal upper sign.
Convolution with \eqref{eq:46} gives
\[
  \begin{gathered}
    f(\ell+t),f(m-t)\ge\frac{c_0}{(2J+1)!}t^{2J+1}\\
    (0<t\le w=c\delta).
  \end{gathered}
\]
For $J=0$, we use \eqref{eq:46}. The support is exact, and $m-\ell\ge2\delta$ permits $w$.
For $a\ge2$,
\[
  \begin{gathered}
    e^{-ma}F(a)\ge
    \frac{1-e^{-\delta(a-1)}}{a(a-1)}
    \ge\frac{c\delta}{(1+a)^2},\\
    Q(a)\le[C\delta^{-1}(1+a)]^{2J}.
  \end{gathered}
\]
Reflection handles $a\le-2$, and \eqref{eq:47} handles the middle. Lemma~\ref{thm:18} applies with
\[
  \begin{gathered}
    p=2J+1,\qquad \nu=2J+2,\qquad w=c\delta,\\
    K\le C[(J+1)L_\delta+J\log(J+2)]\le CL_\delta^3.
  \end{gathered}
\]
Here $K$ covers the norm and endpoint coefficient.
Thus $M=O(L_\delta^3)$, $q=f*u^{*M}>0$, with central logarithmic reserve $O(L_\delta^4)$.

For each conjugate pair we use a sine kernel at half frequency, setting $L_j=2\pi/b_j$ and
$K_j(t)=e^{-a_jt}\sin((b_j/2)t)\mathbf1_{[0,L_j]}(t)\ge0$.
Distributionally,
\[
  \begin{aligned}
    \nu_j&:=((D+a_j)^2+b_j^2)K_j\\
    &=\frac{3b_j^2}{4}K_j+\frac{b_j}2\delta_0
    +\frac{b_j}2e^{-a_jL_j}\delta_{L_j}\ge0.
  \end{aligned}
\]
Thus $\mathcal L\nu_j(s)=[(s-a_j)^2+b_j^2]\mathcal LK_j(s)$.
Put $K_{\rm prod}=*_{j=1}^JK_j$, $\nu_{\rm prod}=*_{j=1}^J\nu_j$,
$L=\sum_jL_j$, and $k=u^{*M}*K_{\rm prod}$. Then
\[
  \phi*k=q*\nu_{\rm prod}.
\]
By \eqref{eq:49}, $L\le CS$, $\sum_j|a_j|L_j\le CS$, and $L_{\min}\ge c\delta$.
For $J=0$, $L=0$ and $\phi*k=q$.

For $J\ge1$, take $r=c'\delta<w/16,L_j/16$.
For $t\in[r,L-r]$, we perturb $t_j=L_jt/L$, $j<J$, within a box of radius
$\xi=crL_{\min}/[J(1+L)]$ and determine the last argument from the sum.
The last argument's displacement is $\le J\xi$, so the arguments stay in their supports and the sines stay above half the baseline $cr/(1+L)$.
With exponential product $\ge e^{-\sum_j|a_j|L_j}$, box volume and $L_{\min}\ge c\delta$ give
\begin{equation}
  \begin{gathered}
    K_{\rm prod}(t)\ge
    e^{-CS-CJ\log((1+L)/r)-CJ\log(J+2)}.
  \end{gathered}
  \label{eq:71}
\end{equation}
For $J=1$ the box is zero-dimensional.
The density of $\nu_{\rm prod}$ is $\ge\prod_j(3b_j^2/4)K_{\rm prod}$, which adds $O(JL_\delta)$ to the logarithmic bound.

Combining \eqref{eq:55} and \eqref{eq:56} gives a reserve $\beta_q$ on
$[\ell+r/4,m+M-r/4]$:
\[
  \begin{aligned}
    \log(1/\beta_q)&\le CM\log(2+M/r)+K\\
    &\quad+Cp\log(p+M+2)\le CL_\delta^4.
  \end{aligned}
\]
For $t\in[\ell+r,m+M+L-r]$ the intersection
\[
  [\ell+r/4,m+M-r/4]\cap[t-L+r/4,t-r/4]
\]
has length $\ge r/2$: both supports exceed $2r$, and the piecewise-affine overlap is smallest at an extreme $t$.
Integrating the density using \eqref{eq:71} with $r/4$ gives
\begin{equation}
  \begin{gathered}
    \phi*k\ge\beta>0\quad\text{on }[\ell+r,m+M+L-r],\\
    \log(1/\beta)\le C(S+L_\delta^4).
  \end{gathered}
  \label{eq:72}
\end{equation}
For $J=0$, we use $q$ directly.
The extreme length-$r$ intervals retain the hinge's positive endpoint sign.

The uniform-power factor has mass one, sup norm $\le1$ and variation $\le2$ (differentiate one factor).
Young's inequality and $\|K_j\|_1\le L_je^{|a_j|L_j}$, $\log_+L_j\le L_j$ give
\[
  \log(1+\|k\|_1+\|k\|_\infty+\TV(k))
  \le CS+CL_\delta^3.
\]

\subsection{Mesh, integer counts and rational witnesses}
We cap $\beta\le1$ and put $T=M+L$ and
$D_0=1+\|\phi\|_\infty\TV(k)+\operatorname{Lip}(\phi)\|k\|_1$,
so that $\phi(v-u)k(u)$ has variation $\le D_0$. Choose an integer
\[
  \begin{gathered}
    n\ge\max\{1,T,4TD_0/\beta\},\qquad h=T/n,\\
    u_i=ih\qquad(i=0,\ldots,n).
  \end{gathered}
\]
The Riemann error is $\le hD_0\le\beta/4$. The endpoint values satisfy $k(0)=k(T)=0$ since $M\ge4$.
For all $n+1$ groups, choose an integer
\begin{equation}
  \begin{gathered}
    Q\ge\max\{1,4\|\phi\|_\infty(T+1)/\beta\},\\
    n_i=\max\{1,\lceil Qk(u_i)\rceil\}.
  \end{gathered}
  \label{eq:75}
\end{equation}
Since $0\le n_i/Q-k(u_i)\le1/Q$, the rounding error is
$h(n+1)\|\phi\|_\infty/Q\le(T+1)\|\phi\|_\infty/Q\le\beta/4$.
Thus $hQ^{-1}\sum_i n_i\phi(v-u_i)\ge\beta/2$ on \eqref{eq:72}.
Outside this interval, nonzero samples have positive endpoint sign:
$v<\ell+r$ implies $v-u_i<\ell+r$, and
$v>m+T-r$ implies $v-u_i>m-r$.
The counts at $u_0=0,u_n=T$ give strict positivity on the open endpoint intervals.
At or outside the support endpoints, all samples vanish. The rank is
\[
  N=\sum_{i=0}^n n_i\le(n+1)(Q\|k\|_\infty+1).
\]
The ceiling bounds together with $J=O(L_\delta^2)$, $M=O(L_\delta^3)$, and
$T=O(L_\delta^3+S)$ give
\[
  \log(n+1),\ \log Q,\ \log(1+\|k\|_\infty)
  \le C(S+L_\delta^4).
\]
Also $\log(1+T)\le C(S+L_\delta^4)$, so
\begin{equation}
  \log N\le C(S+L_\delta^4)\le C\delta^{-1/2}.
  \label{eq:77}
\end{equation}
Here we use Lemma~\ref{thm:17} and boundedness of $\delta^{1/2}L_\delta^4$.
We normalize $n_i$ copies of $e^{u_i}$. Equation \eqref{eq:48} translates thresholds, giving a positive rank-$N$ catalyst with $x\otimes c\prec y\otimes c$.

The product hinge is strictly positive on the open target support, with
$\max(x\otimes c)<\max(y\otimes c)$ and
$\min(x\otimes c)>\min(y\otimes c)$.
The strictness of the proper prefixes follows from the identity
\[
  S_k(z)=\min_t\left(kt+\sum_j(z_j-t)_+\right),
\]
Indeed, prefix equality forces a target minimizer also to minimize the source, with zero hinge difference.
A proper source minimizer lies between the source extremes, inside the target support, giving a contradiction even with ties.
Continuity of finitely many strict prefixes permits a positive rational probability vector of the same length, still an exact catalyst.

\section{Lower bounds: flattening, curvature budget, and contact packing}\label{app:lower}

\begin{lemma}[Explicit all-order margin lift under uniform flattening]\label{thm:22}
Let $x,y\in\Delta_d$ be positive, let $u_d$ be uniform, and put $V=P_2(x)-1/d$ and $x_\eps=(1-\eps)x+\eps u_d$. For every $s\in\overline\R$ and $0\le\eps\le1$,
\begin{equation}
  \Gamma_s(x_\eps,y)-\Gamma_s(x,y)\ge\frac Vd(\eps-\eps^2/2).
  \label{eq:80}
\end{equation}
The same lower bound holds for the change of the attained compactified margin $\Dhat$.
\end{lemma}
\begin{proof}
For positive $z\in\Delta_d$ with velocity $u_d-z$, put $V_z=P_2(z)-1/d$ and $R_s=P_{s-1}(z)/P_s(z)$. This ratio is nonincreasing by log-convexity. For $s<0$, we have $\dot\Gamma_s=R_s/d-1\ge P_{-1}(z)/d^2-1$, with equality at $s=0$, and
\[
  \frac{P_{-1}(z)}{d^2}-1=\sum_i\frac{(z_i-1/d)^2}{z_i}\ge V_z.
\]
The covariance identity
\[
  P_s(z)-\frac1dP_{s-1}(z)
  =\frac1{2d}\sum_{i,j}(z_i-z_j)(z_i^{s-1}-z_j^{s-1})
\]
and $|(t^{s-1})'|\ge1-s$ on $(0,1]$ give, for $0<s<1$,
\[
  \dot\Gamma_s=\frac{P_{s-1}(z)/d-P_s(z)}{(1-s)P_s(z)}
  \ge\frac{V_z}{P_s(z)}\ge\frac{V_z}{d}.
\]
At $s=1$, we have $\dot\Gamma_1=\sum_i(z_i-1/d)(\log z_i-\log(1/d))\ge V_z$. For $1<s\le2$, $(t^{s-1})'\ge s-1$ gives
\[
  \dot\Gamma_s=\frac{s[P_s(z)-P_{s-1}(z)/d]}{(s-1)P_s(z)}
  \ge\frac{sV_z}{P_s(z)}\ge V_z.
\]
For $s\ge2$, $R_s\le R_2=1/P_2(z)$ gives $\dot\Gamma_s\ge[s/(s-1)]V_z/P_2(z)\ge V_z$. Along $x_t$, the velocity $(u_d-x_t)/(1-t)$ and identity $V_{x_t}=(1-t)^2V$ give derivatives at least $(1-t)V/d$. Integration and continuous extension to $\eps=1$ and infinite orders give the bound; minimization gives the margin claim.
\end{proof}

\begin{lemma}[Localized logarithmic-rank curvature budget]\label{thm:23}
Let $c=(c_1,\ldots,c_N)$ be a positive finite probability vector, put $P_c(s)=\sum_jc_j^s$, and fix $0<A<B$. Put $m=(A+B)/2$ and
\[
  \begin{gathered}
    G_c(s)=\log P_c(s)-s\log c_{\max},\\
    w_{A,B}(s)=\min\{s-A,B-s\}.
  \end{gathered}
\]
Then $G_c''\ge0$, $0\le G_c(s)\le\log N$ on $[A,B]$, and
\begin{equation}
  \begin{aligned}
    \int_A^B w_{A,B}(s)G_c''(s)\,ds
    &=G_c(A)+G_c(B)-2G_c(m)\\
    &\le2\log N.
  \end{aligned}
  \label{eq:81}
\end{equation}
For $0<r\le(B-A)/2$ and measurable $E\subseteq[A+r,B-r]$,
\begin{equation}
  \int_E(\log P_c)''(s)\,ds\le\frac{2\log N}{r}.
  \label{eq:82}
\end{equation}
If $c$ catalyzes a positive equal-mass, equal-length pair $(x,y)$ and $F_{x,y}(s)=[P_y(s)-P_x(s)]/[s(s-1)]>0$ on an interval in $(1,\infty)$, then on that interval we have
\begin{equation}
  (\log P_c)''(s)\ge-(\log F_{x,y})''(s).
  \label{eq:83}
\end{equation}
Zero catalyst entries may first be deleted, so $N$ is the effective rank.
\end{lemma}
\begin{proof}
Logarithmic curvature is the variance of $\log c_j$ under weights $c_j^s/P_c(s)$, and $1\le\sum_j(c_j/c_{\max})^s\le N$ for $s>0$. Integrating by parts on each half of the interval gives \eqref{eq:81}. The bound $w_{A,B}\ge r$ on $E$ then gives \eqref{eq:82}.

Write $H_z(t)=\sum_i(z_i-t)_+$ and $\phi(v)=e^{-v}[H_y(e^v)-H_x(e^v)]$. Equal lengths and masses make $\phi$ compactly supported. Direct integration of each hinge gives
\[
  \int_\R\phi(v)e^{sv}\,dv=\frac{P_y(s)-P_x(s)}{s(s-1)}
  \qquad(s>1).
\]
Since $H_z(t)=\max_{0\le k\le n}[\operatorname{Top}_k(z)-kt]$, the product hinge is nonnegative under majorization. Its transform is $F_{x,y}P_c$ by tensor multiplicativity. Because the product hinge is nonnegative, the logarithmic curvature of its transform is a variance, which gives \eqref{eq:83}.
\end{proof}

\subsection{Contact budget and the all-floor family}
\begin{theorem}[Residual-spectrum contact budget]\label{thm:24}
Let positive equal-mass $x,y\in\R^d$ be nonpermutations, with residual length $m$ after multiset cancellation. Put $g=P_y-P_x$, $F(s)=g(s)/[s(s-1)]$ extended entirely, and $C(t)=\#\{i:y_i\le t\}-\#\{i:x_i\le t\}$. Let $v$ count sign changes of $C$'s interval values, ignoring zeros. Then $m\ge2$, $1\le v\le m-1$, and
\begin{equation}
  Z_\R(F)\le v-1\le m-2\le d-2,
  \label{eq:84}
\end{equation}
counting multiplicities, including negative and removable orders. If $F\ge0$, finite contacts have positive even orders $n_j$ with $\sum_jn_j\le d-2$. Thus $k$ quadratic contacts require $d\ge2k+2$, attained below for every $\eta<1/d$.
\end{theorem}
\begin{proof}
The transform Descartes principle bounds real Laplace-transform zeros by sign changes~\cite[Theorem~4]{Bhaskar2014}.
For compactly supported piecewise-continuous $q\not=0$ on a positive-measure set, $v=0$ means that the transform has strict constant sign.
At a sign transition $c$, $(u-c)q(u)$ has $v-1$ changes and
$(e^{-cs}T_q)'=e^{-cs}T_{(u-c)q}$, where $T_q(s)=\int q(u)e^{su}\,du$.
Induction and Rolle's theorem with multiplicities give $N-1\le v-1$ for any finite collection of zeros of total multiplicity $N$. This excludes infinite zero sets and identically zero transforms. Compact support justifies the differentiation.

The integer jumps satisfy $\sum_iJ_i=0$ and $\sum_i|J_i|=2m$. Choosing $b_j\ne0$ in each of $r=v+1$ alternating sign blocks gives
\[
  2m\ge|b_1|+\sum_{j=1}^{r-1}|b_{j+1}-b_j|+|b_r|\ge2r,
\]
so $v\le m-1$, including repeated coordinates and zero crossings. Stieltjes integration by parts gives
\begin{equation}
  H(s):=g(s)/s=-\int_\R C(e^u)e^{su}\,du=(s-1)F(s).
  \label{eq:85}
\end{equation}
We obtain $Z_\R(H)\le v$. Equal mass gives $H(1)=0$, so $v\ge1$, while $m=1$ forces cancellation. The linear factor in the preceding identity accounts for one zero, giving $Z_\R(F)=Z_\R(H)-1$. Nonnegativity forces even contact orders.
\end{proof}

\begin{theorem}[All-floor independent-contact family]\label{thm:25}
Fix an integer $k\ge1$, $d\ge2k+2$, and $0<\eta<1/d$. There are disjoint closed positive-length intervals $I_1<\cdots<I_k$ in $(1,\infty)$, one target $y$, and analytic sources $x_\theta$, $\theta=(\alpha_1,\ldots,\alpha_k)$ on an open neighborhood of $\Theta=\prod_j I_j$, such that:
\begin{enumerate}
\item All coordinates of $x_\theta,y$ exceed $\eta$, and $y_{\min}<x_{\theta,\min}\le x_{\theta,\max}<y_{\max}$ uniformly.
\item Normalized gaps are nonnegative with only quadratic zeros $\alpha_j$: $g_\theta(\alpha_j)=g_\theta'(\alpha_j)=0$, and $g_\theta''(\alpha_j)>0$ is uniformly bounded away from zero. The raw gap $g_\theta$ additionally has simple zeros at zero and one, and no others.
\item $\theta\mapsto x_\theta$ is injective with derivative rank $k$.
\item For one fixed $\mu>0$ and sufficiently small $\eps>0$,
\[
  x_{\theta,\eps}=(1-\eps)x_\theta+\eps u_d,\qquad
  (x_{\theta,\eps},y)\in\K(d,\eta,\mu\eps).
\]
The true attained margins are $\Theta_{\rm family}(\eps)$ uniformly in $\theta$.
\end{enumerate}
Constants may depend on $k,d,\eta$ and the fixed family.
\end{theorem}

\begin{lemma}[Multiplicity-aware exponential Descartes bound]\label{thm:26}
For distinct increasing real $\lambda_i$ and nonzero real $b_i$, the nonzero sum $f(s)=\sum_i b_i e^{\lambda_i s}$ has at most the number of sign changes of $(b_i)$ real zeros, counted with multiplicity.
\end{lemma}
\begin{proof}
We induct on sign changes $V$; the case $V=0$ is immediate. Choose $\lambda_*$ between a sign-changing adjacent pair. The coefficients $b_i(\lambda_i-\lambda_*)$ of $(e^{-\lambda_*s}f)'$ reverse signs before the cut, removing just that change. Induction bounds the derivative's zeros by $V-1$, while multiplicity-aware Rolle gives at least $r-1$ from any finite original zero collection of multiplicity $r$. Hence $r\le V$, which excludes infinite zero sets.
\end{proof}

\begin{proof}[Construction and proof of Theorem~\ref{thm:25}]
Set $m=2k+2$, choose $1<\alpha_1^0<\cdots<\alpha_k^0$ (e.g.\ $2j$), and put $a_i=1/d+\sigma(2i-m-1)>\eta$ for small $\sigma>0$. These target entries sum to $m/d$; we add $d-m$ spectators $1/d$ and preserve
\begin{equation}
  \sum_i z_i,\quad \sum_i z_i^{\alpha_j^0},\quad
  \sum_i z_i^{\alpha_j^0}\log z_i\quad(1\le j\le k).
  \label{eq:86}
\end{equation}
Differentiation makes the $(m-1)$-row Jacobian row-equivalent to evaluation of
\begin{equation}
  \begin{gathered}
    1,\ z^{\beta_1},\ z^{\beta_1}\log z,\ldots,z^{\beta_k},z^{\beta_k}\log z,\\
    \beta_j=\alpha_j^0-1>0,
  \end{gathered}
  \label{eq:87}
\end{equation}
Under $z=e^t$, the confluent exponential ECT system has positive ordered maximal evaluation minors~\cite{Karlin1966}, with positive initial Wronskians
\begin{equation}
  e^{(\sum_i\nu_i\lambda_i)t}
  \left(\prod_i\prod_{r=0}^{\nu_i-1}r!\right)
  \prod_{i<j}(\lambda_j-\lambda_i)^{\nu_i\nu_j}>0.
  \label{eq:88}
\end{equation}
Here $\lambda_0=0<\lambda_1<\cdots$ and $\nu_0=1$; later multiplicities are two except possibly the last.

Signed cofactors give rank $m-1$ and alternating kernel signs. For a small positive parameter, the point $b$ on the oriented analytic IFT level curve has $\operatorname{sign}(b_i-a_i)=(-1)^{i-1}$. The target and source pairs remain disjoint and ordered. The floor constraints and spectators are unchanged, and the source extrema move inward.
In $g=P_y-P_b$, alternating blocks $(+,-)$ and $(-,+)$ meet at equal signs, giving $m$ changes.
The forced zeros at zero, one and the $k$ contacts count $2+2k=m$; Lemma~\ref{thm:26} makes the first two simple and the contacts double, with no other zeros.
The extreme terms dominate in the tails and make both tails positive, so $g>0$ outside $[0,1]$ except at contacts, and $g<0$ inside.
The removable and endpoint gaps are positive, and every double contact has $g''>0$.

Fix $b_m$ and use the other $m-1=2k+1$ active entries as unknowns, imposing mass preservation and
\begin{equation}
  \begin{gathered}
    P_{x_\theta}(\alpha_j)=P_y(\alpha_j),\qquad
    P'_{x_\theta}(\alpha_j)=P'_y(\alpha_j),\\
    1\le j\le k.
  \end{gathered}
  \label{eq:89}
\end{equation}
The square Jacobian is row-equivalent to an ECT evaluation matrix, so it is nonsingular. The analytic IFT gives a source map that retains interlacing on a product neighborhood. The $m$ sign changes and the forced zeros still attain the Descartes bound, so the signs away from the zeros and the exact multiplicities persist.
Choose disjoint ordered closed positive-length intervals in this neighborhood; for $k=1$ use $I_1=[2-\rho,2+\rho]$. Compactness makes floors, endpoints and quadratic coefficients uniformly strict. Equal sources have equal contact sets, hence equal parameters. Differentiating $g_\theta'(\alpha_j)=0$ shows that a zero source tangent gives $g_\theta''(\alpha_j)v_j=0$ for all $j$, proving rank $k$.

The sources are uniformly nonuniform, so $\mu=(2d)^{-1}\min_\theta(P_{x_\theta}(2)-1/d)>0$. Lemma~\ref{thm:22} gives
\begin{equation}
  \begin{aligned}
    \Gamma_s(x_{\theta,\eps},y)-\Gamma_s(x_\theta,y)
    &\ge\frac{P_{x_\theta}(2)-1/d}{d}(\eps-\eps^2/2)\\
    &\ge\mu\eps\qquad(0\le\eps\le1),
  \end{aligned}
  \label{eq:90}
\end{equation}
including removable and infinite orders. Flattening preserves the floor, and
\begin{equation}
  \begin{aligned}
    v_j(\theta)&:=\left.\partial_\eps g_{\theta,\eps}(\alpha_j)\right|_0\\
    &=\alpha_j\left(P_{x_\theta}(\alpha_j)-\frac1dP_{x_\theta}(\alpha_j-1)\right)>0.
  \end{aligned}
  \label{eq:91}
\end{equation}
Strict covariance for nonuniform sources makes the bracket positive. Compactness bounds the coefficients and Taylor errors uniformly, so evaluating the gap at any contact gives the $O(\eps)$ upper bound on the margin.
\end{proof}

\begin{lemma}[Uniform annular negative curvature]\label{thm:27}
For the family of Theorem~\ref{thm:25}, fixed $B,\kappa,\eps_*>0$ exist such that
\begin{equation}
  \begin{gathered}
    (\log F_{\theta,\eps})''(s)\le-\kappa/\eps\\
    \bigl(s\in\alpha_j+[B\sqrt\eps,2B\sqrt\eps]\bigr)
  \end{gathered}
  \label{eq:92}
\end{equation}
for every $j,\theta$ and $0<\eps\le\eps_*$. The windows lie in fixed separated positive-order neighborhoods in one fixed $[a,b]\Subset(1,\infty)$, at least $r_*>0$ from its endpoints. The threshold is fixed before any requests, menu or entropy budget.
\end{lemma}
\begin{proof}
Put $a_j=g_{\theta,0}''(\alpha_j)$, $\underline a=\min_{j,\theta}a_j>0$, $\overline v=\max_{j,\theta}v_j>0$ and $B^2=8\overline v/\underline a$. Uniformly for $b\in[B,2B]$, analyticity and compactness give
\[
  \begin{aligned}
    g_{\theta,\eps}(\alpha_j+b\sqrt\eps)
    &=\eps(v_j+a_jb^2/2)+O(\eps^{3/2}),\\
    g'_{\theta,\eps}(\alpha_j+b\sqrt\eps)&=a_jb\sqrt\eps+O(\eps),\\
    g''_{\theta,\eps}(\alpha_j+b\sqrt\eps)&=a_j+O(\sqrt\eps).
  \end{aligned}
\]
Thus $gg''-(g')^2$ has leading coefficient $a_jv_j-a_j^2b^2/2\le-3\underline a^2B^2/8$. Since $0<g\le C\eps$ by \eqref{eq:90} and the expansion, shrinking the threshold absorbs $(-\log[s(s-1)])''$ and gives
\begin{equation}
  \begin{gathered}
    (\log F_{\theta,\eps})''(s)\le-\kappa/\eps,\\
    s\in[\alpha_j+B\sqrt\eps,\alpha_j+2B\sqrt\eps].
  \end{gathered}
  \label{eq:93}
\end{equation}
After reducing the threshold, the fixed separations and the outer interval keep the windows uniformly away from the endpoints.
\end{proof}

Lemma~\ref{thm:23} gives the following inequality for every compatible finite catalyst:
\begin{equation}
  (\log P_c)''(s)\ge-(\log F_{\theta,\eps})''(s).
  \label{eq:94}
\end{equation}
Pereira and Plosker give the transform representation and its multiplier under tensoring~\cite[Theorem~3.1, Eq.~(3.1), Observation~3.2, preprint v2]{Pereira2013}. The curvature inequality follows here by taking the second logarithmic derivative: for a nonnegative product hinge, this derivative is a variance.
With $G_c=\log P_c-s\log c_{\max}$, we have $G_c''\ge0$ and $0\le G_c\le\log\rank(c)$ on positive orders, and
\begin{equation}
  \begin{aligned}
    &\int_a^b\min\{s-a,b-s\}G_c''(s)\,ds\\
    &\quad=G_c(a)+G_c(b)-2G_c((a+b)/2)\\
    &\quad\le2\log\rank(c).
  \end{aligned}
  \label{eq:95}
\end{equation}

\subsection{Finite workloads and subset-uniform packing}
\begin{lemma}[Uniform negative-curvature windows]\label{thm:29}
For fixed $d\ge4$ and $0<\eta<1/d$, the all-floor order-two seed and moving construction in Appendix~\ref{app:lower} give one analytic family $x_\alpha$, a fixed target $y=y_0$, and an interval $I=[\alpha_0-\rho,\alpha_0+\rho]$ with $\alpha_0=2$. After reducing only the fixed lift threshold, there are positive $\mu,L,\kappa,\eps_0$ such that, with $S=[\alpha_0-2\rho,\alpha_0+2\rho]\Subset(1,\infty)$,
\begin{equation}
  \begin{gathered}
    \Dhat(x_{\alpha,\eps},y)\ge\mu\eps,\\
    (\log F_{\alpha,\eps})''(\alpha+q\sqrt\eps)\le-\kappa/\eps
    \quad(L\le q\le2L),\\
    F_{\alpha,\eps}(s)=[P_y(s)-P_{x_{\alpha,\eps}}(s)]/[s(s-1)].
  \end{gathered}
  \label{eq:97}
\end{equation}
All these orders lie in $S$. The family and each affine lift with $\eps<1$ are injective in $\alpha$.
\end{lemma}
\begin{proof}
We use the $k=1$ specialization of Theorem~\ref{thm:25} at $\alpha_0=2$, with the symmetric interval specified there. Lemma~\ref{thm:27} gives \eqref{eq:97} with $L=B$, after shrinking its threshold so $2L\sqrt{\eps_0}\le\rho$. This places every annulus in $S$. The construction gives injectivity, which affine flattening preserves for $\eps<1$.
\end{proof}

\begin{proposition}[A finite witness family with a subset rank bound]\label{thm:30}
Fix the family and constants of Lemma~\ref{thm:29}. For
\[
  0<\eps\le\min\{\eps_0,1/2,(\rho/(4L))^2\},\qquad
  Q=\left\lfloor\frac\rho{2L\sqrt\eps}\right\rfloor,
\]
choose, before any catalyst is given,
\[
  \begin{gathered}
    \alpha_i=\alpha_0-\rho/2+2(i-1)L\sqrt\eps\quad(1\le i\le Q),\\
    F_\eps=\{(x_{\alpha_i,\eps},y):1\le i\le Q\}.
  \end{gathered}
\]
These $Q\ge2$ distinct pairs belong to $\K(d,\eta,\mu\eps)$ and have disjoint curvature windows $E_i=[\alpha_i+L\sqrt\eps,\alpha_i+2L\sqrt\eps]$. Every finite positive catalyst $c$ that works for a subset indexed by $T\subseteq\{1,\ldots,Q\}$ satisfies
\begin{equation}
  \log\rank(c)\ge\frac{\rho\kappa L}{2\sqrt\eps}|T|.
  \label{eq:98}
\end{equation}
The statement allows $T$ to be chosen after $c$: the original witness family itself is fixed independently of $c$.
\end{proposition}
\begin{proof}
The definitions and $2L\sqrt\eps\le\rho/2$ put all centers in $I$ and all windows in $[\alpha_0-\rho/2,\alpha_0+\rho]\subset S$. Each window has length $L\sqrt\eps$, and successive windows have a gap of that same length. The margin lift places the pairs in the class, and injectivity in Lemma~\ref{thm:29} makes them distinct. For any compatible subset, the curvature inequality gives $G_c''\ge\kappa/\eps$ on each of its windows, while $G_c''\ge0$ everywhere. On $[A,B]=[\alpha_0-2\rho,\alpha_0+2\rho]\subset(1,\infty)$ the tent weight is at least $\rho$ on every window. Consequently
\[
  2\log\rank(c)\ge\rho\sum_{i\in T}\int_{E_i}G_c''(s)\,ds
  \ge\frac{\rho\kappa L}{\sqrt\eps}|T|,
\]
which proves the claim, including the empty subset trivially.
\end{proof}

\begin{proof}[Proof of Theorem~\ref{thm:workload}]
Let $\delta_u>0$ be a common threshold for the individual and full-class upper bounds, with constants $C_I,C_U$. For a workload of $m\le M$ pairs choose individual catalysts $c_i$ from Theorem~\ref{thm:16}. Their tensor product $c=\bigotimes_{i=1}^m c_i$ catalyzes every pair: tensoring a majorization relation with any probability vector preserves it, as follows by tensoring its doubly stochastic map with the identity. Its log effective rank is the sum of the $m$ log ranks and is at most $C_I M\delta^{-1/2}$. Alternatively use the full-class catalyst of Theorem~\ref{thm:14}, of log rank at most $C_U\delta^{-1}$. Choose the cheaper construction. Both are finite positive rational catalysts. This proves the upper bound with $C=\max\{C_I,C_U\}$.

For the lower bound use Lemma~\ref{thm:29}. Shrink $\eps_0$ once more so $\eps_0\le1/2$ and $\eps_0\le(\rho/(4L))^2$, and take $\delta_0\le\min\{\delta_u,\mu\eps_0\}$. Given $\delta,M$, set
\[
  \eps=\delta/\mu,\qquad Q=\left\lfloor\frac\rho{2L\sqrt\eps}\right\rfloor,
  \qquad m=\min\{M,Q\}.
\]
Take the first $m$ members of the fixed witness family in Proposition~\ref{thm:30}. They belong to $\K(d,\eta,\delta)$. Every exact rank-$N$ common catalyst then satisfies
\[
  \log N\ge\frac{\rho\kappa Lm}{2\sqrt\eps}.
\]
Since $Q\ge\rho/(4L\sqrt\eps)$, put $B_* =\rho\kappa L/2$ and $b_* =\rho/(4L)$ to obtain
\[
  \begin{aligned}
    \log N&\ge B_*\min\{M\eps^{-1/2},b_*\eps^{-1}\}\\
    &\ge B_*\min\{\sqrt\mu,b_*\mu\}
    \min\{M\delta^{-1/2},\delta^{-1}\}.
  \end{aligned}
\]
This proves the lower bound with a positive constant independent of $M,\delta$. For ordered workloads of exactly $M$, repeat an existing pair until that size is reached. For exactly $M$ distinct pairs, add unused distinct members of the injective lifted contact family. Adding constraints cannot reduce the common minimum rank, and the upper proof already handles $M$ pairs. This completes the proof.
\end{proof}

\section{Compact projection sets and catalyst selection}\label{app:selection}
Fix the family of Theorem~\ref{thm:25} and a nonempty compact $A\subseteq\Theta$.
Put $J_j=\pi_jA$ and $J=\bigcup_jJ_j$. Constants and thresholds depend
only on the family. For small $r$, we have
\begin{equation}
  V_J(r)=\sum_jV_{J_j}(r).
  \label{eq:99}
\end{equation}

\subsection{Projection geometry and the common catalyst}
\begin{lemma}[Compact-set geometry, uniformly in the set]\label{thm:31}
Let $J\subset\R$ be nonempty compact, with complementary gap lengths
$g_j$ in its convex hull (countably many at most; none for a singleton).
For $r>0$,
\begin{equation}
  V_J(r)=\Leb(J)+2r+\sum_j\min\{g_j,2r\}.
  \label{eq:100}
\end{equation}
For fixed $a>0$,
\begin{equation}
  \min\{1,a\}V_J(r)\le V_J(ar)\le\max\{1,a\}V_J(r).
  \label{eq:101}
\end{equation}
With $\eps=r^2$, we also have
\[
  \begin{aligned}
    \int_\R\frac{dt}{\eps+\dist(t,J)^2}
    &=\frac{\Leb(J)}\eps+\frac\pi{\sqrt\eps}\\
    &\quad+\sum_j\frac2{\sqrt\eps}\arctan\frac{g_j}{2\sqrt\eps},
  \end{aligned}
\]
\[
  \begin{aligned}
    \frac\pi4\eps^{-1}V_J(\sqrt\eps)
    &\le\int_\R\frac{dt}{\eps+\dist(t,J)^2}\\
    &\le\frac\pi2\eps^{-1}V_J(\sqrt\eps).
  \end{aligned}
\]
\end{lemma}
\begin{proof}
A complementary gap contributes $\min\{g,2r\}$ and
$(2/\sqrt\eps)\arctan(g/(2\sqrt\eps))$ to the two identities.
The rays contribute $2r$ and $\pi/\sqrt\eps$, while $J$ contributes
$\Leb(J)$ and $\Leb(J)/\eps$. Countable additivity gives the identities,
with $\sum_jg_j\le\max J-\min J$.
Monotonicity and $\min\{g,2ar\}\le a\min\{g,2r\}$ prove
\eqref{eq:101} for $a\ge1$. Reversing the comparison covers $a\le1$.
To compare the integral with the neighborhood volume term by term, use
$(\pi/4)\min\{u,1\}\le\arctan u\le(\pi/2)\min\{u,1\}$ for $u\ge0$.
\end{proof}

We apply Lemmas~\ref{thm:23}, \ref{thm:27} in Appendix~\ref{app:lower},
using the distance $r_*>0$ from the endpoints of the tent interval.
Put $q=\log\rank(c)$ and $G_c(s)=\log P_c(s)-s\log c_{\max}$.
Each projected center is a coordinate of some point in $A$, so \eqref{eq:92}, \eqref{eq:94}
give $G_c''\ge\kappa/\eps$ on the disjoint sets
\[
  E_j=J_j+[B\sqrt\eps,2B\sqrt\eps]
  =\tfrac32B\sqrt\eps+(J_j)_{B\sqrt\eps/2}.
\]
The tent bound and \eqref{eq:101} imply
\[
  2q\ge\frac{r_*\kappa}{\eps}\sum_j\Leb(E_j)
  \ge c\eps^{-1}\sum_jV_{J_j}(\sqrt\eps).
\]
This proves the lower bound, including $q\ge c\eps^{-1/2}$ for singletons.

For $\theta\in\prod_jJ_j$, write
\[
  \begin{gathered}
    H_z(t)=\sum_i(z_i-t)_+,\\
    \phi_{\theta,\eps}(v)=e^{-v}
    [H_y(e^v)-H_{x_{\theta,\eps}}(e^v)],\\
    F_{\theta,\eps}(r)=\int\phi_{\theta,\eps}(v)e^{rv}\,dv,\\
    A_{\theta,\eps}(r)=\int|\phi_{\theta,\eps}(v)|e^{rv}\,dv.
  \end{gathered}
\]
The hinge difference has support $[\ell,m]=[\log y_{\min},\log y_{\max}]$.
The strict inequalities between the source and target extrema give uniform $a_0,c_0>0$ with
\[
  \phi_{\theta,\eps}(\ell+z),\phi_{\theta,\eps}(m-z)\ge c_0z
  \quad(0<z\le a_0).
\]
Choose $a_0<(m-\ell)/4$, a uniform supremum/Lipschitz bound $H\ge1$,
and a fixed $R_0>\max I_k+1$ as specified below.
Flattening gives $\phi_{\theta,\eps}\ge\phi_{\theta,0}$.
The quadratic Taylor bounds at contacts and positivity away from them give
\[
  F_{\theta,0}(r)\ge c\min\{1,\min_j|r-\alpha_j|^2\}
\]
for $|r|\le R_0$. The lift gives $F_{\theta,\eps}\ge c\eps$ by
$e^u-1\ge u$ and the uniform positive gap-to-$F$ factor, whose
removable values are $d$ at zero and one at one.
Using $0<A_{\theta,\eps}\le C$ and
$\min_j|r-\alpha_j|\ge\dist(r,J)$ gives, on the whole hull,
\begin{equation}
  \begin{gathered}
    \frac{F_{\theta,\eps}(r)}{A_{\theta,\eps}(r)}
    \ge c_1\min\{1,\eps+\dist(r,J)^2\},\\
    |r|\le R_0.
  \end{gathered}
  \label{eq:105}
\end{equation}
We use a truncated exponential envelope whose slope depends on the distance to the projected contact set.

Set $D=m-\ell$ and
$h_J(r)=\gamma\min\{1,\eps+\dist(r,J)^2\}$ on $[-R_0,R_0]$.
Then $\sqrt{h_J}$ is $\sqrt\gamma$-Lipschitz.
We define $w>0$ on $[0,T]$ by specifying its log slope. The slope is
$+R_0$ on the first width-$D$ pad, then follows $r'=-h_J(r)$ until it reaches
$-R_0$, and stays at $-R_0$ on the final width-$D$ pad.
Since $h_J$ is Lipschitz and $h_J\ge\gamma\eps$, the slope on the middle
interval is uniquely defined by
$u-D=\int_{r(u)}^{R_0}dq/h_J(q)$.
The slope is continuous and absolutely continuous, so $w$ is $C^1$
and log-concave. Normalizing $\max w=1$ gives $\min w=e^{-E}$, where
\[
  \begin{gathered}
    T=2D+\int_{-R_0}^{R_0}\frac{dr}{h_J(r)},\\
    E=R_0D+\max\left\{
    \int_0^{R_0}\frac{r\,dr}{h_J(r)},
    \int_{-R_0}^0\frac{|r|\,dr}{h_J(r)}\right\}.
  \end{gathered}
\]
Put $B_J(\eps)=\eps^{-1}V_J(\sqrt\eps)$.
Lemma~\ref{thm:31} and $1/\min\{1,\eps+t^2\}\le1+1/(\eps+t^2)$ give
\[
  \int_{-R_0}^{R_0}\frac{dr}{h_J(r)}
  \le\gamma^{-1}\left(2R_0+\frac\pi2B_J(\eps)\right).
\]
As $B_J(\eps)\ge2\eps^{-1/2}$ and
$E\le R_0D+R_0\int dr/h_J(r)$, we obtain
\begin{equation}
  T+E\le CB_J(\eps).
  \label{eq:106}
\end{equation}

\textit{Full and cutoff windows.}
At an anchor $u_0$ of slope $r$, put $a(u)=\sqrt{h_J(r(u))}$.
The speed bound gives $|a'|\le\sqrt\gamma a^2$ almost everywhere,
including on the pads. For $\gamma D\le1/2$ and $|u-u_0|\le D$, comparison
gives $a(u)\le2a(u_0)$ since $a(u_0)\le\sqrt\gamma$. Hence
\[
  0\le1-\frac{w(u)}{w(u_0)e^{r(u-u_0)}}\le2h_J(r)D^2.
\]
Extend $w$ by zero and define
\[
  \begin{gathered}
    I_\theta(t)=\int\phi_{\theta,\eps}(v)w(v-t)\,dv,\\
    A_{w,\theta}(t)=\int|\phi_{\theta,\eps}(v)|w(v-t)\,dv.
  \end{gathered}
\]
On full windows, the integral and error bound equal a common positive
factor times $F_{\theta,\eps}(r)$ and $2h_J(r)D^2A_{\theta,\eps}(r)$.
Choosing $2\gamma D^2\le c_1/2$, \eqref{eq:105} yields
$I_\theta(t)\ge(c_1\eps/2)A_{w,\theta}(t)$.

As $T\ge2D$, a window meets at most one cutoff.
At the lower cutoff, the first exponential pad gives more weight near $m$.
Either the retained portion lies in the nonnegative cap $[m-a_0,m]$,
or it contains that entire cap. After factoring out the endpoint exponential,
the subcap $z\in[1/(2R_0),1/R_0]$ contributes $c/R_0^2$, whereas the negative
mass is at most $He^{-R_0a_0}/R_0$. We choose $R_0$ with $1/R_0\le a_0$
large enough that the negative mass is at most one quarter of the positive mass.
This gives $I_\theta\ge A_{w,\theta}/2$.
Reflection handles the upper cutoff, whose slope $-R_0$ favors $\ell$.
Together these estimates give
\begin{equation}
  I_\theta(t)\ge c_2\eps A_{w,\theta}(t).
  \label{eq:107}
\end{equation}
We fix $R_0$ before choosing the reserve and $\gamma$.
For $0<a<a_0/4$, every window with
$\ell-T+a\le t\le m-a$ contains a full width-$a$ endpoint cap
or the whole support. Consequently $A_{w,\theta}\ge ca^2e^{-E}$ and
\begin{equation}
  \begin{gathered}
    I_\theta(t)\ge\beta:=c_3\eps e^{-E}>0,\\
    \theta\in\prod_jJ_j,\quad \ell-T+a\le t\le m-a.
  \end{gathered}
  \label{eq:108}
\end{equation}
Take $c_3,\eps_*\le1$, so $\beta\le1$.
Outside this interval all nonzero samples are nonnegative.

For $f_t(u)=\phi_{\theta,\eps}(t+u)w(u)$ on $[0,T]$,
unimodality gives $\TV(f_t)\le HT+2H\le C(T+1)$ uniformly.
Choose
\[
  \begin{gathered}
    n=\left\lceil\max\{1,T,8T[C(T+1)+H]/\beta\}\right\rceil,\\
    \lambda=T/n,\qquad Q=\lceil8H(T+1)/\beta\rceil,\\
    n_j=\max\{1,\lceil Qw(j\lambda)\rceil\},\quad 0\le j\le n.
  \end{gathered}
\]
Here $\lambda\le1$, and the Riemann error including the right endpoint
is at most $\lambda[C(T+1)+H]\le\beta/8$.
As $0\le n_j/Q-w(j\lambda)\le1/Q$, the rounding error is at most
$\lambda(n+1)H/Q\le H(T+1)/Q\le\beta/8$.
We obtain $\sum_{j=0}^n n_j\phi_{\theta,\eps}(t+j\lambda)>0$
on the central interval. Positive endpoint signs and $n_0,n_n>0$
give strict positivity on the open endpoint intervals.
The sum vanishes at the support ends and outside.

Normalizing $n_j$ copies of each raw coordinate $e^{-j\lambda}$
gives a spectrum whose product hinge is this translated sum. The spectrum
is therefore an exact common catalyst for the hull, returned in the same
pure product state.
Its rank satisfies
\[
  \begin{gathered}
    N=\sum_{j=0}^n n_j\le(n+1)(Q+1),\\
    \log N\le2E+C\log(1/\eps)+C\log(T+1)\le CB_J(\eps),
  \end{gathered}
\]
by \eqref{eq:106}.

Strict positivity of the hinge and strict inequalities at the extrema give strict proper prefixes by
Appendix~\ref{app:individual}'s sorted-prefix argument.
The finitely many continuous slacks on compact $\prod_jJ_j$ have a positive
minimum, so the slacks remain positive for a nearby positive rational spectrum of the same rank.

This proves \eqref{eq:projectionlaw}.
The true margin is $\Theta(\eps)$, between the lift's $\mu\eps$ and
the $O(\eps)$ gap at any contact.
Set $\eps=\delta/\mu$ and use \eqref{eq:101} with
$a=\mu^{-1/2}$ to obtain \eqref{eq:projectiondelta}.

\begin{corollary}[Fixed-set consequences]\label{thm:32}
For $k=1$, fixed nonempty compact $J\subset I_1$ and $0\le s\le1$,
if $V_J(r)=\Theta(r^{1-s})$ as $r\downarrow0$, then
\[
  \log N(J,\delta/\mu)=\Theta(\delta^{-(1+s)/2}).
\]
If only the Minkowski dimension
$s=1-\lim_{r\downarrow0}\log V_J(r)/\log r$ exists, then
\[
  \lim_{\delta\downarrow0}
  \frac{\log\log N(J,\delta/\mu)}{\log(1/\delta)}=\frac{1+s}2.
\]
Dimension alone does not imply an exact $\Theta$ power.
\end{corollary}
\begin{proof}
Substitution of $r=\sqrt\delta$ in \eqref{eq:projectiondelta} gives the first claim.
Taking logarithms gives the second, using
$\log V_J(\sqrt\delta)=((1-s)/2+o(1))\log\delta$
and $O(1)$ logarithmic comparison factors.
\end{proof}

\subsection{Selection capacity and menu laws}
\begin{proof}[Proof of Theorem~\ref{thm:menu}]
For fixed $c$, its compatibility set
$C_c=\{\theta:x_{\theta,\eps}\otimes c\prec y\otimes c\}$
is closed by prefix continuity. With Lemma~\ref{thm:27}'s constants, set
\[
  B_j(c)=\{a\in I_j:G_c''(a+B\sqrt\eps)\ge\kappa/\eps\}.
\]
The curvature bound on the annuli gives $C_c\subseteq\prod_jB_j(c)$.
The shifted sets are disjoint and lie where the tent weight is bounded below, so
$\sum_j\Leb(B_j(c))\le C\eps q$, where $q=\log\rank c$.
Product containment and AM--GM give
\begin{equation}
  \begin{aligned}
    \mathbb P(\theta\in C_c)
    &\le\frac{\prod_j\Leb(B_j(c))}{\prod_j|I_j|}\\
    &\le C(\eps q)^k.
  \end{aligned}
  \label{eq:109}
\end{equation}
Nonempty $C_c$ also forces $q\ge c\eps^{-1/2}$.
A covering menu of peak log rank $Q$ has
$1\le CL(\eps Q)^k$ and $Q\ge c\eps^{-1/2}$, proving the menu lower bound.

For supported randomized selectors, we have $p_l\le C(\eps q_l)^k$, so
\[
  \begin{aligned}
    \mathbb E q_Z
    &\ge c\eps^{-1}\sum_l p_l^{1+1/k}\\
    &\ge c\eps^{-1}e^{-H(Z)/k}
    \ge c\eps^{-1}e^{-h/k}.
  \end{aligned}
\]
Jensen's inequality applies to $e^{(\log p_Z)/k}$ since
$\mathbb E\log p_Z=-H(Z)$ is finite; Tonelli justifies countable sums
and costs. Each label of positive probability has cost at least $c\eps^{-1/2}$.
If the expected cost is infinite, the bound holds directly.

For a closed box $A=\prod_jJ_j$, the projection upper bound gives
\[
  \log N(A,\eps)\le
  C\left(\eps^{-1/2}+\eps^{-1}\sum_j|J_j|\right).
\]
We divide each $I_j$ into $l$ equal intervals and assign one rational catalyst
per closed box. We use half-open boundary conventions to make the selector measurable.
Taking $l=\lfloor L^{1/k}\rfloor\ge L^{1/k}/2$ gives $l^k\le L$ boxes costing
$C(\eps^{-1/2}+\eps^{-1}L^{-1/k})$.
For $l=\lfloor e^{h/k}\rfloor\ge e^{h/k}/2$, the uniform product prior
gives $l^k$ equally likely labels and $H(Z)=k\log l\le h$;
the expected cost is at most
$C(\eps^{-1/2}+\eps^{-1}e^{-h/k})$.
The calibration is $\eps=\delta/\mu$.
\end{proof}

\begin{proof}[Proof of Corollary~\ref{cor:cartesian}]
We work with $\eps=\delta/\mu$ and $m_0=m$.
Take $C_0=2\max\{B,1\}/\sqrt\mu$ and $c_0$ small enough for this
separation in the shortest interval.
For a catalyst serving a nonempty grid subset $T$, put
$q=\log\rank c$. Its projected $\sqrt\eps$ neighborhoods are disjoint,
so the projection lower bound gives
$q\ge c\eps^{-1/2}\sum_j\#\pi_jT$.
Since $|T|\le\prod_j\#\pi_jT$, AM--GM yields
$q\ge c\eps^{-1/2}|T|^{1/k}$.
Some menu entry serves at least $\lceil M/L\rceil$ tuples, proving the lower bound.

For the upper bound, put $l=\lfloor L^{1/k}\rfloor\le m_0$.
Divide each coordinate grid into $l$ nonempty groups of at most
$\lceil m_0/l\rceil$ values.
The $l^k\le L$ product groups are compact. Each projection neighborhood has
length at most $2\sqrt\eps\lceil m_0/l\rceil$.
Each group has a finite rational catalyst costing
$C\eps^{-1/2}\lceil m_0/l\rceil$ by the projection upper bound.
The claim follows from $l\ge L^{1/k}/2$, $m_0/L^{1/k}\ge1$ and the fixed calibration.
Injectivity makes distinct tuples distinct requests.
\end{proof}

\section{Exact certificates for calibrated spectral drift}\label{app:drift}
The extrema are due to Horodecki, Oppenheim, and Sparaciari~\cite[Lemma~1]{Horodecki2018}. The quantitative upper bounds follow from Theorem~\ref{thm:16}.

\subsection{Adverse spectra and rank cost}
For $p\in\Delta_d^\downarrow$ and $r\ge0$, define the raw $\ell_1$ balls
\begin{equation}
  \begin{aligned}
    B_r(p)&=\{q\in\Delta_d^\downarrow:\|q-p\|_1\le r\},\\
    \Cloud_{r_x,r_y}(x,y)&=B_{r_x}(x)\times B_{r_y}(y).
  \end{aligned}
  \label{eq:clouddef}
\end{equation}
The greatest and least ball members in majorization order satisfy
\begin{equation}
  \Fl_r(p)\prec q\prec\St_r(p)\qquad(q\in B_r(p)).
  \label{eq:extrema}
\end{equation}
The map $\St_r$ transfers $r/2$ from the smallest coordinates first to the largest, stopping at $(1,0,\ldots,0)$. The map $\Fl_r$ clips to $[l,h]$ with $\sum_i(p_i-h)_+=\sum_i(l-p_i)_+=r/2$, or gives the uniform spectrum if feasible. Both maps equal $p$ at $r=0$~\cite{Horodecki2018}.
For nonempty $\mathcal A$, $N(\mathcal A)$ is the minimum effective rank of a finite positive common catalyst ($\infty$ if infeasible). The minimum is attained whenever a common catalyst exists, since effective ranks are integers.

\begin{theorem}[Exact adverse-pair reduction]\label{thm:cloudreduction}
Let $x,y\in\Delta_d^\downarrow$, $r_x,r_y\ge0$, and $x^+=\St_{r_x}(x)$, $y^-=\Fl_{r_y}(y)$. For every finite positive probability catalyst $c$, we have
\begin{equation}
  \begin{aligned}
    &c\text{ catalyzes every pair in }\Cloud_{r_x,r_y}(x,y)\\
    &\hspace{12mm}\Longleftrightarrow\quad x^+\otimes c\prec y^-\otimes c.
  \end{aligned}
  \label{eq:cloudiff}
\end{equation}
In particular,
\begin{equation}
  N(\Cloud_{r_x,r_y}(x,y))=N(x^+,y^-),
  \label{eq:cloudrank}
\end{equation}
and the exact worst prefix slack is
\begin{equation}
  \inf_{(\widehat x,\widehat y)\in\Cloud_{r_x,r_y}(x,y)}
  s_c(\widehat x,\widehat y)=s_c(x^+,y^-).
  \label{eq:cloudslack}
\end{equation}
If every cloud spectrum is positive, its worst normalized margin is
\begin{equation}
  \inf_{(\widehat x,\widehat y)\in\Cloud_{r_x,r_y}(x,y)}
  \Dhat(\widehat x,\widehat y)=\Dhat(x^+,y^-).
  \label{eq:cloudmargin}
\end{equation}
For finitely many such clouds, put
\[
  \begin{aligned}
    \mathcal W&=\bigcup_{i=1}^m\Cloud_{r_{x,i},r_{y,i}}(x_i,y_i),\\
    F_{\mathrm{adv}}&=\{(\St_{r_{x,i}}(x_i),\Fl_{r_{y,i}}(y_i)):1\le i\le m\}.
  \end{aligned}
\]
Their feasible-catalyst sets agree, so $N(\mathcal W)=N(F_{\mathrm{adv}})$.
\end{theorem}
\begin{proof}
By Eq.~\eqref{eq:extrema} and tensor stability, we have
\[
  \widehat x\otimes c\prec x^+\otimes c
  \prec y^-\otimes c\prec\widehat y\otimes c
\]
if $c$ catalyzes the adverse pair. Since the adverse pair belongs to the cloud, the converse and Eq.~\eqref{eq:cloudrank} follow. For each proper prefix, we have
\[
  \begin{aligned}
    &T_k(\widehat y\otimes c)-T_k(\widehat x\otimes c)\\
    &\quad\ge T_k(y^-\otimes c)-T_k(x^+\otimes c).
  \end{aligned}
\]
The adverse pair attains equality at every proper prefix, so minimizing over $k$ gives Eq.~\eqref{eq:cloudslack}.

Power-sum Schur-convexity for $r<0,r>1$, Schur-concavity for $0<r<1$, entropy and log-sum Schur-concavity at removable branches, and extreme-coordinate inequalities at endpoints give, by Eq.~\eqref{eq:gamma},
\[
  \Gamma_r(\widehat x,\widehat y)\ge\Gamma_r(x^+,y^-)
  \qquad(r\in\overline\R).
\]
Since the adverse pair belongs to the cloud, minimizing over the orders gives Eq.~\eqref{eq:cloudmargin}. Applying Eq.~\eqref{eq:cloudiff} to each cloud proves the claim for their union.
\end{proof}
A correlated subset has no larger cost, but equality can fail if the subset excludes the adverse pair. A joint radius budget likewise requires an adverse pair that belongs to the joint set and attains both extrema.

\begin{corollary}[Effective margin and drifted workload law]\label{cor:driftworkload}
Fix $d\ge4$, $0<\eta<1/d$, and set
\begin{equation}
  \Lambda_\eta=\frac{4(1+\log(2/\eta))}{\eta}.
  \label{eq:Lambdaeta}
\end{equation}
There exist $C_{d,\eta},\delta_0>0$ such that for $m\le M$ centers $(x_i,y_i)\in\K_{d,\eta,\delta}$, $0<\delta\le\delta_0$, and $0\le r_{x,i},r_{y,i}\le\eta$, if
\begin{equation}
  \deff:=\delta-\Lambda_\eta\max_i(r_{x,i}+r_{y,i})>0,
  \label{eq:effmargin}
\end{equation}
one positive rational catalyst serves the union of clouds with
\begin{equation}
  \log\rank(c)\le C_{d,\eta}
  \min\{M\deff^{-1/2},\deff^{-1}\}.
  \label{eq:driftupper}
\end{equation}
For one center, the bound is $\log N(\Cloud_{r_x,r_y}(x,y))\le C_{d,\eta}\deff^{-1/2}$.
For common radii define
\begin{equation}
  \begin{aligned}
    &U^{\mathrm{drift}}_M(d,\eta,\delta;r_x,r_y)\\
    &\quad=\sup_{\substack{F\subseteq\K_{d,\eta,\delta}\\1\le|F|\le M}}
    N\!\left(\bigcup_{(x,y)\in F}\Cloud_{r_x,r_y}(x,y)\right).
  \end{aligned}
  \label{eq:driftcost}
\end{equation}
The following holds uniformly for $0\le r_x,r_y\le\eta$ and $r_x+r_y\le\delta/(2\Lambda_\eta)$:
\begin{equation}
  \log U^{\mathrm{drift}}_M
  =\Theta_{d,\eta}\!\left(\min\{M\delta^{-1/2},\delta^{-1}\}\right).
  \label{eq:driftsharp}
\end{equation}
Constants and the small-margin threshold are independent of these radii and $M$.
\end{corollary}
\begin{proof}
For zero-sum $z$, the bound $|z_j|\le\|z\|_1/2$ follows from equality of the positive and negative variations. Cloud coordinates are thus at least $\eta/2$. With this coordinate floor, Theorem~\ref{thm:34} (Appendix~\ref{app:prelim}) gives
\[
  \begin{aligned}
    &\Dhat(\St_{r_{x,i}}(x_i),\Fl_{r_{y,i}}(y_i))\\
    &\quad\ge\delta-\Lambda_\eta(r_{x,i}+r_{y,i})\ge\deff.
  \end{aligned}
\]
The adverse workload lies in $\K_{d,\eta/2,\deff}$ with size at most $M$, so Theorems~\ref{thm:workload} and~\ref{thm:cloudreduction} give Eq.~\eqref{eq:driftupper}, including positive rational witnesses. We choose $\delta_0$ below the small-margin thresholds for both coordinate floors.
For Eq.~\eqref{eq:driftsharp}, $\deff\ge\delta/2$ gives the upper bound. Since each cloud contains its center, $U^{\mathrm{drift}}_M\ge U_M(d,\eta,\delta)$. Theorem~\ref{thm:workload} then gives the lower bound and the existence of hard instances.
\end{proof}

\subsection{Finite certificates and the critical radius}
\begin{proposition}[Prefix reserve and exact radius certification]\label{prop:slackcertificate}
For probability spectra $x,y,\widehat x,\widehat y$ of length $d$ and a finite positive probability catalyst $c$, we have
\begin{equation}
  \begin{aligned}
    s_c(\widehat x,\widehat y)&\ge s_c(x,y)\\
    &\quad-\tfrac12\bigl(\|\widehat x-x\|_1+\|\widehat y-y\|_1\bigr).
  \end{aligned}
  \label{eq:slacklip}
\end{equation}
Thus $r_x+r_y\le2s_c(x,y)$ certifies the Cartesian cloud at the same rank; strict inequality gives positive uniform reserve.
For rational $x,y,c$ and nonnegative rational $a,b$,
\[
  q_c(\rho)=s_c(\St_{a\rho}(x),\Fl_{b\rho}(y)),\qquad\rho\ge0,
\]
is continuous, nonincreasing, and piecewise affine with finitely many rational pieces. Rational breakpoint comparisons determine its nonnegative region, which, if nonempty, is an initial closed interval, possibly $[0,\infty)$.
\end{proposition}
\begin{proof}
For equal-mass vectors $u,v$, we have
\[
  \begin{gathered}
    T_k(u)=\max_{|S|=k}\sum_{j\in S}u_j,\\
    |T_k(u)-T_k(v)|\le\tfrac12\|u-v\|_1.
  \end{gathered}
\]
Subset sums are bounded by the total positive variation of $u-v$. Applying $\|(u-v)\otimes c\|_1=\|u-v\|_1$ to source and target and minimizing over proper prefixes proves the bound.

The extrema are affine with rational coefficients on finitely many intervals and are constant after saturation. Forming products with rational $c$, sorting at order crossings, taking prefix sums, and taking their minimum preserve continuity and the piecewise affine form with rational coefficients. The clouds are nested, so Eq.~\eqref{eq:cloudslack} gives monotonicity. The test consists of finitely many affine inequalities.
\end{proof}
The main-text example uses $c=(3/5,2/5)$ and $r_x=r_y=1/1000$. The coordinates, extrema, and seven gaps are rational, with a minimum gap of $1/1000$ at $k=3$. The nominal second prefix violates majorization by $1/100$. Since the center belongs to the cloud, this violation excludes rank one and makes the rank-two witness optimal.

For fixed $x,y\in\Delta_d^\downarrow$ and $a,b\ge0$, $a+b>0$, put
\[
  \begin{aligned}
    u_\rho&=\St_{a\rho}(x),\qquad v_\rho=\Fl_{b\rho}(y),\\
    \mathcal F(\rho,s)&=\frac{P_{v_\rho}(s)-P_{u_\rho}(s)}{s(s-1)},
  \end{aligned}
\]
with removable extensions at $s=0,1$.
\begin{theorem}[Quadratic critical drift boundary]\label{thm:criticalradius}
Let $d\ge4$ and $\rho_*>0$. Suppose $u_\rho,v_\rho$ remain strictly positive near $\rho_*$ from below, with a real-analytic extension through $\rho_*$ on that branch. Suppose all compactified normalized gaps at $(u_{\rho_*},v_{\rho_*})$ are strictly positive except at a single $\alpha>1$, and
\begin{equation}
  \begin{gathered}
    \mathcal F(\rho_*,\alpha)=\partial_s\mathcal F(\rho_*,\alpha)=0,\\
    \partial_s^2\mathcal F(\rho_*,\alpha)>0,\qquad
    \partial_\rho\mathcal F(\rho_*,\alpha)<0.
  \end{gathered}
  \label{eq:criticalconditions}
\end{equation}
Then, as $\rho\uparrow\rho_*$, we have
\begin{equation}
  \begin{aligned}
    \Dhat(u_\rho,v_\rho)&=\Theta(\rho_*-\rho),\\
    \log N(\Cloud_{a\rho,b\rho}(x,y))
    &=\Theta\bigl((\rho_*-\rho)^{-1/2}\bigr).
  \end{aligned}
  \label{eq:criticalrank}
\end{equation}
A finite positive rational common catalyst attains the upper order. No finite catalyst exists for $\rho\ge\rho_*$. Constants depend on the fixed path and boundary geometry.
\end{theorem}
\begin{proof}
Set $\tau=\rho_*-\rho$, $t=s-\alpha$, $A=-\partial_\rho\mathcal F(\rho_*,\alpha)>0$, and $B=\partial_s^2\mathcal F(\rho_*,\alpha)/2>0$. Analyticity gives
\[
  \begin{aligned}
    \mathcal F(\rho_*-\tau,\alpha+t)
    &=A\tau+Bt^2\\
    &\quad+O(\tau^2+\tau|t|+|t|^3).
  \end{aligned}
\]
For fixed small $|t|$ and small $\tau>0$, the remainder can be absorbed into fractions of $A\tau+Bt^2$, giving $\mathcal F\asymp\tau+t^2$. The comparison $\Gamma_s\asymp\mathcal F$ holds because $P_{u_\rho}(s),s,s-1$ stay away from zero and
\[
  \Gamma_s=\frac{\log(1+s(s-1)\mathcal F/P_{u_\rho}(s))}{s-1}.
\]
Strict boundary gaps and uniform joint continuity give a positive minimum on the compactified complement. Evaluating at $\alpha$ gives the matching upper bound on the margin. With a common positive coordinate floor, Theorem~\ref{thm:16} and Theorem~\ref{thm:cloudreduction} give the upper bound on the order of the cloud's log rank cost.

Differentiating the analytic expansion gives, uniformly for $q$ in fixed compact intervals,
\begin{equation}
  \begin{aligned}
    &\partial_s^2\log\mathcal F(\rho_*-\tau,\alpha+q\sqrt\tau)\\
    &\quad=\frac1\tau\frac{2B(A-Bq^2)}{(A+Bq^2)^2}+O(\tau^{-1/2}).
  \end{aligned}
  \label{eq:criticalcurvature}
\end{equation}
We choose $q_1>q_0>\sqrt{A/B}$. On $E_\tau=[\alpha+q_0\sqrt\tau,\alpha+q_1\sqrt\tau]$, the curvature is $\le-\kappa/\tau$, with $\kappa>0$, for small $\tau$. This interval stays inside $[A_0,B_0]\Subset(1,\infty)$ at a fixed distance from its endpoints. Lemma~\ref{thm:23} (Appendix~\ref{app:lower}) gives
\[
  \begin{gathered}
    (\log P_c)''\ge\kappa/\tau\text{ on }E_\tau,\\
    \int_{E_\tau}(\log P_c)''\le C\log\rank(c).
  \end{gathered}
\]
The interval's length $(q_1-q_0)\sqrt\tau$ yields the matching $\Omega(\tau^{-1/2})$ bound.

At $\rho_*$ an exact catalyst gives a nonnegative, nonzero product hinge: strict off-contact gaps and multiplicativity of power sums exclude permutation-equivalent products. Its Laplace transform is strictly positive at every real order, contradicting $\mathcal F(\rho_*,\alpha)P_c(\alpha)=0$. Larger clouds contain this boundary pair and are infeasible.
\end{proof}
The result applies to nondegenerate interior contacts on the relevant analytic branch. It does not classify endpoint or degenerate boundaries.

\section{Preparation noise, exact-return obstructions, and reuse}\label{app:noise}
All spaces are finite dimensional. The ideal catalyst is pure, $C=\proj{\chi_c}$ with squared Schmidt spectrum $c$, unless stated otherwise. Calibration specifies the full pure source and target states $\Psi_\theta,\Phi_\theta$, including their bases. Perturbations are states on the same spaces.

\subsection{Joint stability and finite reuse}
\begin{theorem}[Joint stability of an ideal common catalyst]\label{thm:stability}
Suppose one catalyst $C$ and CPTP maps $\Lambda_\theta$ satisfy
\begin{equation}
  \Lambda_\theta(\Psi_\theta\otimes C)=\Phi_\theta\otimes C
  \qquad(\theta\in\Theta).
  \label{eq:idealchannels}
\end{equation}
Suppose the input and prepared catalyst are initially uncorrelated, with
\begin{equation}
  \begin{gathered}
    D(\rho_\theta,\Psi_\theta)\le\eps,\qquad D(\widetilde C,C)\le\zeta,\\
    \tfrac12\|\widetilde\Lambda_\theta-\Lambda_\theta\|_\diamond\le\nu,
  \end{gathered}
  \label{eq:noiseassumptions}
\end{equation}
where $\widetilde\Lambda_\theta$ is CPTP and $D(\rho,\sigma)=\frac12\|\rho-\sigma\|_1$. Then
\begin{equation}
  D\!\left(\widetilde\Lambda_\theta(\rho_\theta\otimes\widetilde C),
  \Phi_\theta\otimes C\right)\le\eps+\zeta+\nu.
  \label{eq:jointnoise}
\end{equation}
The bound is uniform; for $\rho_\theta=(1-\eps)\Psi_\theta+\eps\tau$, it applies to any $\tau$ without learning the branch.
\end{theorem}
\begin{proof}
Diamond distance, contractivity, and the tensor triangle inequality give
\[
  \begin{aligned}
    &D\!\left(\widetilde\Lambda_\theta(\rho_\theta\otimes\widetilde C),
    \Phi_\theta\otimes C\right)\\
    &\quad\le\nu+D(\rho_\theta\otimes\widetilde C,\Psi_\theta\otimes C)\\
    &\quad\le\nu+\eps+\zeta.
  \end{aligned}
\]
For a contaminated input, the trace distance satisfies $D((1-\eps)\Psi_\theta+\eps\tau,\Psi_\theta)
=\eps D(\tau,\Psi_\theta)\le\eps$.
\end{proof}
Partial trace and the triangle inequality give, for output $\Omega$ and $q=\eps+\zeta+\nu$,
\[
  \begin{gathered}
    D(\Omega_S,\Phi_\theta)\le q,\quad D(\Omega_C,C)\le q,\\
    D(\Omega,\Omega_S\otimes C)\le2q.
  \end{gathered}
\]
The bounds may be capped by one. These bounds imply neither exact return nor independence, and the proof does not require an LOCC assumption.

\begin{corollary}[Finite reuse and calibrated workload cost]\label{cor:reuse}\label{cor:combined}
Fix $T$ calibrated requests satisfying Eq.~\eqref{eq:idealchannels} with the same $C$. At stage $t$, supply $\rho_t$ independent of earlier outputs and catalyst, with $D(\rho_t,\Psi_t)\le\eps_t$. Let $\widetilde\Lambda_t$ be CPTP on input and catalyst, with $\frac12\|\widetilde\Lambda_t-\Lambda_t\|_\diamond\le\nu_t$.
If $D(\widetilde C_0,C)\le\zeta_0$, all retained outputs and the final catalyst satisfy
\begin{equation}
  D\!\left(\Omega^{(T)},\bigotimes_{t=1}^T\Phi_t\otimes C\right)
  \le\zeta_0+\sum_{t=1}^T(\eps_t+\nu_t).
  \label{eq:reuseapp}
\end{equation}
The catalyst may correlate with earlier outputs.

For requests from $m\le M$ calibrated clouds satisfying Corollary~\ref{cor:driftworkload}, the ideal catalyst can also satisfy
\begin{equation}
  \log\rank(c)\le C_{d,\eta}\min\{M\deff^{-1/2},\deff^{-1}\}.
  \label{eq:reusecost}
\end{equation}
Reuse adds errors, not ideal rank; Eq.~\eqref{eq:reuseapp} is sufficient, not an optimal error law.
\end{corollary}
\begin{proof}
Let $e_{t-1}$ be the distance of the joint state from $\Phi_1\otimes\cdots\otimes\Phi_{t-1}\otimes C$. Appending the independent input increases the distance bound by $\eps_t$. Applying the ideal channel tensored with the identity does not increase the distance. By the diamond norm bound, replacing the ideal channel with the actual channel adds at most $\nu_t$, even when the catalyst is correlated with retained outputs. The comparison output is $\Phi_1\otimes\cdots\otimes\Phi_t\otimes C$, so
\[
  e_t\le e_{t-1}+\eps_t+\nu_t,\qquad e_0\le\zeta_0.
\]
Induction on the stage gives Eq.~\eqref{eq:reuseapp}. Corollary~\ref{cor:driftworkload} gives Eq.~\eqref{eq:reusecost}, and Nielsen's criterion~\cite{Nielsen1999} gives pair-specific LOCC maps that include the basis changes.
\end{proof}
With uniform errors, the reuse bound guarantees an error budget $\beta$ if $\zeta_0+T(\eps+\nu)\le\beta$. The assumptions exclude adversarial input correlations and unmodeled memory. The channel error $\nu_t$ includes all stage operations, with no assumption relating rank to accuracy.

\subsection{Exact-return obstructions}
\begin{proposition}[Depolarization forbids exact pure-output return]\label{prop:depolarization}
For entangled pure $\Phi_y$, finite pure $C$, $0<\eps\le1$, and any pure $\Psi_x$, no deterministic LOCC map satisfies
\begin{equation}
  \begin{aligned}
    &\Lambda\!\left(\left[(1-\eps)\Psi_x+
    \eps\frac{I_{AB}}{d_A d_B}\right]\otimes C\right)\\
    &\hspace{25mm}=\Phi_y\otimes C.
  \end{aligned}
  \label{eq:depolimpossible}
\end{equation}
The map may depend on the complete mixed input.
\end{proposition}
\begin{proof}
Purity forces every positive-weight mixture component to have the same output. Linearity and the product-basis expansion of $I_{AB}/(d_A d_B)$ thus force
\[
  \Lambda(\proj{ab}\otimes C)=\Phi_y\otimes C
  \quad\text{for every }a,b.
\]
The input Schmidt rank is $N=\rank(c)$, whereas the output rank is $r_yN>N$. A local Kraus branch acts as $M\mapsto AMB^{\mathsf T}$ on coefficient matrices and thus cannot increase rank. This contradicts the requirement that every nonzero branch yield the pure output.
\end{proof}
Mixed-to-mixed catalysis~\cite{Eisert2000} and approximate return are not excluded.

\begin{proposition}[Separable-contamination floor]\label{prop:contamination}
Let $\rho_\eps=(1-\eps)\Psi_x+\eps\tau_{\mathrm{sep}}$, with $0<\eps<1$ and $\tau_{\mathrm{sep}}$ separable across Alice and Bob. If a deterministic LOCC map with finite pure catalyst $C$ satisfies
\begin{equation}
  \Lambda(\rho_\eps\otimes C)=\omega\otimes C,
  \label{eq:exactreturnmixed}
\end{equation}
then for every pure target $\Phi_y=\proj{\psi_y}$,
\begin{equation}
  \begin{aligned}
    1-\langle\psi_y|\omega|\psi_y\rangle&\ge\eps(1-y_{\max}),\\
    D(\omega,\Phi_y)&\ge\eps(1-y_{\max}).
  \end{aligned}
  \label{eq:contaminationfloor}
\end{equation}
The bounds also hold for PPT contamination and $\eps=1$, independently of rank; attainability is not claimed.
\end{proposition}
\begin{proof}
By extremality of the pure catalyst marginal, each component must return $C$. Because this marginal is pure, each component's output factorizes:
\[
  \begin{aligned}
    \Lambda(\Psi_x\otimes C)&=\omega_0\otimes C,\\
    \Lambda(\tau_{\mathrm{sep}}\otimes C)&=\omega_1\otimes C,\\
    \omega&=(1-\eps)\omega_0+\eps\omega_1.
  \end{aligned}
\]
Logarithmic negativity $E_N(\sigma)=\log\|\sigma^{T_B}\|_1$ is an LOCC monotone~\cite{Plenio2005} and additive by trace-norm multiplicativity:
\[
  \begin{aligned}
    E_N(\omega_1)+E_N(C)
    &\le E_N(\tau_{\mathrm{sep}})+E_N(C)\\
    &=E_N(C).
  \end{aligned}
\]
It follows that $E_N(\omega_1)=0$, or equivalently $\omega_1^{T_B}\ge0$, also for PPT contamination. The unit trace of the partial transpose gives
\[
  \begin{aligned}
    \Tr(\Phi_y\omega_1)
    &=\Tr(\Phi_y^{T_B}\omega_1^{T_B})\\
    &\le\lambda_{\max}(\Phi_y^{T_B})=y_{\max},
  \end{aligned}
\]
since $\Phi_y^{T_B}$ has eigenvalues $y_i,\pm\sqrt{y_i y_j}$. The inequality $\Tr(\Phi_y\omega_0)\le1$ gives the first bound. Applying the measurement $\{\Phi_y,I-\Phi_y\}$ gives the second bound via $D(\omega,\Phi_y)\ge1-\Tr(\Phi_y\omega)$. At $\eps=1$, only $\omega_1$ is needed.
\end{proof}
For a maximally entangled rank-$d$ target, the floor is $\eps(1-1/d)$; Theorem~\ref{thm:stability} permits catalyst error.

\subsection{Accessible flags and fixed-channel neighborhoods}
\begin{proposition}[Branch-uniform flagged workload]\label{prop:flagged}
For a finite pure-state workload $F=\{(x_i,y_i):1\le i\le m\}$, let $F_A$ be a classical flag that Alice can read and communicate to Bob. For every distribution $p$, put
\begin{equation}
  \begin{aligned}
    \rho_p^{\mathrm{flag}}&=\sum_i p_i\proj{i}_{F_A}\otimes\Psi_{x_i},\\
    \sigma_p^{\mathrm{flag}}&=\sum_i p_i\proj{i}_{F_A}\otimes\Phi_{y_i}.
  \end{aligned}
  \label{eq:flagstates}
\end{equation}
A common catalyst $C$ for $F$ admits one controlled LOCC channel, independent of $p$, with
\begin{equation}
  \begin{aligned}
    \Lambda_{\mathrm{ctrl}}(\rho_p^{\mathrm{flag}}\otimes C)
    &=\sigma_p^{\mathrm{flag}}\otimes C\\
    &\qquad\text{for every }p.
  \end{aligned}
  \label{eq:flagconversion}
\end{equation}
Conversely, uniform catalysis over all $p$ catalyzes every member of $F$. The minimum ideal rank is $N(F)$ and satisfies Theorem~\ref{thm:workload}'s upper bound if $m\le M$ and $F\subseteq\K_{d,\eta,\delta}$.
\end{proposition}
\begin{proof}
For each pair, we choose an LOCC map with $C$. Alice measures the classical flag nondestructively and communicates $i$. Executing the selected map proves Eq.~\eqref{eq:flagconversion} by linearity. Conversely, concentrating $p$ on one label gives a fixed flag, which is a free local ancilla, and hence catalysis of that pair. Minimizing rank proves the claim.
\end{proof}
Discarding the flag leaves $\sum_i p_i\Phi_{y_i}\otimes C$. An unflagged decomposition supplies no classical label for selecting the branch. Recovery before catalysis requires showing that an LOCC recovery channel exists.

\begin{lemma}[Neighborhood return; cf.~Son et al.~\cite{Son2026}]\label{lem:neighborhood}
Fix a CPTP map $\Lambda$ and catalyst state $C$. If $\Tr_S\Lambda(\rho\otimes C)=C$ for every $\rho$ within some positive trace distance of a state $\rho_0$, the equality holds for every system state $\rho$.
\end{lemma}
\begin{proof}
Set $R(\rho)=\Tr_S\Lambda(\rho\otimes C)$. For any $\sigma$, we choose $t>0$ small enough that $\rho_t=(1-t)\rho_0+t\sigma$ lies in the neighborhood. Linearity gives $C=(1-t)C+tR(\sigma)$, hence $R(\sigma)=C$.
\end{proof}
This known implication~\cite{Son2026} requires exact neighborhood return for one fixed channel. Pair-specific calibration, flagged families, and nonzero-error reuse do not imply that condition.

\end{document}